\documentclass[prb,amsfonts,amssymb,floats,twocolumn,aps,floatfix,longbibliography,10pt, nofootinbib,groupedaddress,superscriptaddress]{revtex4-2}
\usepackage{nameref}
\usepackage{graphicx}
\usepackage{graphics}
\usepackage{amsmath}
\usepackage{amssymb}
\usepackage{amsfonts}
\usepackage{dsfont}
\usepackage{color}
\usepackage[mathscr]{euscript}
\definecolor{darkblue}{rgb}{0, 0, 0.8}
\usepackage[colorlinks=true, breaklinks=true, linkcolor=red, citecolor=blue, urlcolor=blue]{hyperref} 
\usepackage{hyperref}
\usepackage{subfigure}
\usepackage{xfrac}
\usepackage{bm}
\usepackage{kantlipsum}
\usepackage{enumitem}
\usepackage{tikz}
\usepackage{framed}
\usepackage{graphicx}
\usepackage{subfigure}
\usepackage{cleveref}
\usepackage{array}
\usepackage{MnSymbol}

\newcommand{\ket}[1]{\ensuremath{|#1\rangle}}

\newcommand{\bra}[1]{\ensuremath{\langle#1|}}

\allowdisplaybreaks[1]

\newcommand{\e}{\ensuremath{e}}
\newcommand{\one}{\ensuremath{\mathds{1}}}

\renewcommand{\dag}{^\dagger}
\newcommand{\pdag}{^{\phantom{\dagger}}}
\newcommand{\hH}{\ensuremath{\hat{H}}}
\newcommand{\hU}{\ensuremath{\hat{U}}}
\newcommand{\hT}{\ensuremath{\hat{T}}}
\newcommand{\hc}{\ensuremath{\hat{c}}}
\newcommand{\ha}{\ensuremath{\hat{a}}}

\newcommand{\LLP}{\ensuremath{{\rm LLP}}}
\newcommand{\eff}{\ensuremath{{\rm eff}}}
\newcommand{\hermconj}{\ensuremath{{\rm h.c.}}}

\newcommand{\textmath}[1]{\ensuremath{\text{\textit{#1}}}}
\newcommand{\vect}[1]{\ensuremath{\boldsymbol{#1}}}

\begin{document}

\title{Bose polarons in one-dimensional lattice systems: spectral functions and entanglement spectra}

\author{Selma Youcef Khodja}
\affiliation{Center for Nonlinear Phenomena and Complex Systems, Universit\'e Libre de Bruxelles, CP 231, Campus Plaine, 1050 Brussels, Belgium}
\affiliation{International Solvay Institutes, 1050 Brussels, Belgium}

\author{Ivan Amelio}
\affiliation{Center for Nonlinear Phenomena and Complex Systems, Universit\'e Libre de Bruxelles, CP 231, Campus Plaine, 1050 Brussels, Belgium}
\affiliation{Department of Physics and Astronomy, Ghent University, Krijgslaan 281, 9000 Gent, Belgium}

\author{Nathan Goldman}
\affiliation{Center for Nonlinear Phenomena and Complex Systems, Universit\'e Libre de Bruxelles, CP 231, Campus Plaine, 1050 Brussels, Belgium}
\affiliation{International Solvay Institutes, 1050 Brussels, Belgium}
\affiliation{Laboratoire Kastler Brossel, Coll\`ege de France, CNRS, ENS-Universit\'e PSL, Sorbonne Universit\'e, 11 Place Marcelin Berthelot, 75005 Paris, France}

\author{Laurens Vanderstraeten}
\affiliation{Center for Nonlinear Phenomena and Complex Systems, Universit\'e Libre de Bruxelles, CP 231, Campus Plaine, 1050 Brussels, Belgium}

\date{\today}

\begin{abstract}
We investigate the spectral properties of a mobile impurity immersed in a one-dimensional Bose gas on the lattice in its superfluid phase, from weak boson-boson repulsion to the Tonks-Girardeau limit, using exact diagonalization. We show how impurity-boson interactions modify the spectral branches and how increasing boson-boson repulsion suppresses multiboson bound states and drives the spectrum toward the Tonks-Girardeau regime, where it approaches the one-dimensional Fermi-polaron limit. To elucidate the microscopic structure of the polaron cloud, we introduce a momentum- and energy-resolved polaron entanglement spectrum that identifies the bath excitations dressing selected spectral branches. This analysis provides a microscopic view on polaron formation and assesses the validity of the Bogoliubov-Chevy variational approach. Finally, we investigate impurities in dipolar Bose gases with strong crystalline correlations. The polaron spectrum shows band folding at the ordering wave vector, flatter dispersions, and additional Wigner-polaron-like features. Our results show how momentum-resolved polaron spectroscopy can probe correlated bosonic baths beyond the weakly interacting regime.
\end{abstract}

\maketitle

\section{Introduction}

The polaron problem describes the formation of a dressed quasiparticle resulting from the interaction between a mobile impurity and a quantum many-body bath. Originally introduced by Landau and Pekar~\cite{Landau:1948ijj} 
in the context of electrons interacting with phonons in polar crystals, the concept has since appeared in many different areas of condensed matter and quantum many-body physics~\cite{Franchini2021review, Scazza2022review, Grusdt2025, Massignan2026}. Notably, ultracold atomic gases have provided a clean and highly tunable platform to investigate impurity problems experimentally, where impurity-bath interactions can be controlled using Feshbach resonances~\cite{Chin2010}. Moreover, polarons naturally emerge as excitons in transition-metal dichalcogenide heterostructures~\cite{Sidler2016}. In recent years, particular attention has been devoted to exploring how polaron formation can be used as a probe for revealing unconventional quantum phases in the bath~\cite{Massignan2026}. 

In this context, the polaron spectral function $A(q,\omega)$ has proven a powerful observable, showing the momentum-energy resolved dispersion of the different polaronic branches as well as their spectral broadening due to dressing with the bath particles. In experiments, $A(q \simeq 0,\omega)$ is accessible through the absorption spectrum of an optical laser in 2D semiconductor devices~\cite{Sidler2016} or of radiofrequency $\pi$-pulses in ultracold atom experiments~\cite{Schirotzek2009, Koschorreck2012, Hu2016, Jorgensen2016}. Momentum resolution can be implemented in ultracold atom setups by exploiting Bragg scattering~\cite{Casteels2011, Henke2025, Hennebichler2026}, or Raman spectroscopy~\cite{PhysRevX.10.041019}.

Bose polarons, i.e., polarons that live in a bosonic bath, are generally more difficult to understand than their fermionic counterparts. In a fermionic bath, the Pauli exclusion principle restricts the number of particles that can participate in the dressing of the impurity. In contrast, bosons can accumulate around the impurity, leading to strong dressing effects, many-body bound states, and non-perturbative correlations \cite{Grusdt2025,7vdd-8vb4}. For attractive impurity-boson interactions, this raises the question of how boson-boson repulsion stabilizes the system and prevents an unlimited pile-up of bosons around the impurity~\cite{Schmidt2022,7vdd-8vb4}. Understanding the structure of the resulting quasiparticle and the mechanisms responsible for its dressing remains a nontrivial problem, especially in low-dimensional systems and in the presence of quantum orders. Most analytical approaches to the Bose polaron problem rely on Bogoliubov theory together with truncated variational approaches such as the Chevy ansatz~\cite{Chevy2006, Li2014}. These methods provide a useful description in the weakly interacting regime where the impurity mainly couples to low-energy density fluctuations of the bath. However, in one dimension and for stronger interactions, quantum fluctuations and many-body correlations become increasingly important, rendering the validity of these approximations less clear.

One-dimensional bosonic systems are particularly interesting because interactions and quantum fluctuations play a much stronger role than in higher dimensions, and have been studied intensively, both on the theoretical and experimental levels \cite{Giamarchi2003, Cazalilla2011}. The Lieb-Liniger model \cite{Lieb1963b, Lieb1963a}, describing interacting bosons in the continuum, exhibits a crossover between a weakly interacting regime that is described by the Bogoliubov approximation (although any finite interaction prohibits the formation of a true condensate in one dimension) and a strongly interacting Tonks-Girardeau regime \cite{Girardeau1960} that is effectively described by weakly interacting fermions. Its lattice version, the Bose-Hubbard model, shows a similar phenomenology complemented by specific lattice effects, such as the formation of Mott insulator phases, finite-bandwidth effects and repulsively bound states. These features make the one-dimensional Bose-Hubbard model a particularly rich playground for investigating polaron formation. 

In this work, we investigate a mobile impurity immersed in a one-dimensional interacting Bose gas on a lattice in its superfluid phase. Our main focus is set on the momentum-resolved polaron spectral function $A(q,\omega)$, which reveals the structure of the impurity dressing across different interaction regimes. We use exact diagonalization as the main numerical method in order to access the full excitation spectrum. This allows us to go beyond perturbative approximations and effective field theory descriptions of the bath \cite{Lamacraft2009, Kantian2014}. We further compare the exact results with Bogoliubov theory and the Chevy variational ansatz in the regime where these approaches are expected to be reliable.

A central aspect of this work is the characterization of the impurity dressing through momentum- and energy-resolved polaron entanglement spectra between impurity and bath degrees of freedom. This allows us to identify which bath modes contribute to the formation of the different polaron branches and provides a direct way to benchmark approximate descriptions against exact calculations. In particular, this diagnostic shows that the collective density modes of the bath (Bogoliubov excitations in a weakly-interacting superfluid bath, or type I and type II excitations in a strongly interacting bath) account for only part of the polaron dressing: higher-energy excitations already contribute at weak coupling and become increasingly important at strong coupling.

In a next step, we will also investigate the effect of strong bath correlations and broken translational symmetry on the polaron spectral function. In particular, we consider a Bose gas with dipolar interactions, which induce crystalline correlations in the bath and lead to a rich spectral structure. In the ultracold atom context, strong dipolar interactions can be engineered using atoms with a magnetic moment~\cite{Chomaz2022}, polar molecules~\cite{Gadway2016} or Rydberg states~\cite{Adams2019}. Moreover, dipolar interactions also describe interlayer excitons in bilayer systems; a bosonic exciton crystal has been recently demonstrated in a moir\'e heterostructure~\cite{Qi2026}, and dipolar excitonic quantum wires can be realized at atomically sharp lateral interfaces~\cite{Vandoolaeghe2026}. This extension to dipolar interactions will show how our diagnostics can be used to study polaron dressing also in ordered regimes, and we will reveal features that are reminiscent of polaron formation in electronic Wigner crystals~\cite{Smoleski2021, Amelio2024ed, Amelio2024insulators, Wang2026spectroscopy, Zhang2025, Adlong2026, Nyhegn2026}. 

The paper is organized as follows. In Sec.~\ref{sec:model} we introduce the model and discuss the main properties of the bath through its dynamic structure factor. In Sec.~\ref{sec:methods} we present the numerical and analytical methods used in this work. In Sec.~\ref{sec:polaron_sec} we analyze the main features and dressing mechanisms of the polaron in the superfluid phase of the Bose-Hubbard model. In Sec.~\ref{sec:bc_ent}, we present a further analysis by assessing the validity of the Bogoliubov-Chevy ansatz and investigating the polaron entanglement spectrum. In Sec.~\ref{sec:ordered_baths} we apply our framework to an extension of the model that includes dipolar interactions, where we examine how crystalline order in the bath affects the polaron spectrum; we compare this situation to the one where the density modulation is imposed by an external periodic potential. Finally, we conclude in Sec.~\ref{sec:conclusion}.

\section{Model}
\label{sec:model}

The first part of this paper deals with an impurity particle immersed in a bosonic lattice superfluid, which plays the role of the bath. In Sec.~\ref{subsec:bath}, we first review the physics of the superfluid bath, described by a one-dimensional Bose-Hubbard model at low densities. The dynamic structure factor of the superfluid is studied in Sec.~\ref{subsec:dsf}. The free dispersion of the impurity and its coupling to the bath are presented in Sec.~\ref{subsec:impurity}.

\subsection{The bath}
\label{subsec:bath}

We consider a one-dimensional Bose lattice gas at zero temperature with on-site repulsive interactions, described by the Bose-Hubbard model (BHM) \cite{Fisher1989, Jaksch1998} at filling $n=N/L<1$, where $N$ is the  number of bosons and $L$ the length of the chain. Periodic boundary conditions are assumed in the rest of this work. The bath Hamiltonian reads
\begin{multline}
    \hat{H}_b = -J\sum_j \left( \hat{a}^\dagger_j \hat{a}_{j+1} + \hat{a}^\dagger_{j+1} \hat{a}_{j} \right) \\
     + \frac{U}{2} \sum_j \hat{a}^\dagger_j \hat{a}^\dagger_j \hat{a}_j \hat{a}_j - \mu \sum_j \hat{a}^\dagger_j \hat{a}_j,
\label{eq:Hamiltonian_bath}
\end{multline}
where $\hat{a}_j^\dagger$ creates a boson on site $j$. The parameters are the hopping strength $J$, the boson-boson on-site interaction strength $U$, and the chemical potential $\mu$ that determines the boson density $n$. We introduce momentum-space operators as
\begin{equation}
    \hat{b}_k = \frac{1}{\sqrt{L}} \sum_{j=0}^{L-1} \e^{-ikj} \hat{a}_j,
\end{equation}
where the momentum $k$ is quantized in units of $2\pi/L$. In terms of the momentum operators, the Hamiltonian is written as
\begin{equation}
    \hat{H}_b = \sum_k \epsilon_k \hat{b}_k^\dagger \hat{b}_k  + \frac{U}{2L} \sum_{k,p,q} \hat{b}_{k+q}^\dagger \hat{b}_{p-q}^\dagger \hat{b}_{k}\hat{b}_{p},
\end{equation}
with 
\begin{equation} \label{eq:ek_single}
    \epsilon_k=-2J\cos k-\mu
\end{equation}
denoting the single-particle dispersion. 

In the dilute regime ($n\ll1$), the low-energy physics of the Bose-Hubbard model is described by a continuum model with contact interaction known as the Lieb-Liniger model \cite{Lieb1963b, Lieb1963a}, for which the effective interaction strength is determined by the parameter 
\begin{equation} \label{eq:gamma}
\gamma = \frac{U}{2J n}\;.
\end{equation}
In this regime, the system is always superfluid at zero temperature and for any repulsive interaction $\gamma>0$. In this 1D context, true long-range order is only possible in the non-interacting case, as the Mermin-Wagner-Hohenberg theorem \cite{Hohenberg1967, Mermin1966} forbids condensation at any finite value of $\gamma$. The ground state is instead a quasicondensate with algebraically decaying correlation functions. The effective low-energy description of the quasicondensate at finite $\gamma$ is given by the Luttinger liquid field theory \cite{Haldane1981a, Haldane1981b}, in which the low-energy excitations are described as collective density fluctuations with a linear dispersion.

Nonetheless, in the weakly interacting regime the density excitation spectrum is well described by the Bogoliubov approximation that assumes a true condensation~\cite{pitaevskii_stringari_2016}. In particular, this approximation provides a qualitative description of the excitation modes, which feature a sharp linear dispersion at low momentum and free-particle behavior at higher momentum. In the strongly interacting regime, instead, the bosons behave like impenetrable particles and can be mapped to weakly interacting fermionic particles \cite{Girardeau1960} as long as local observables, which do not involve an odd number of particles, are probed. In this Tonks-Girardeau (TG) regime, properties such as the dynamic structure factor and, as we will see, the polaron dressing, are the same as for a non-interacting Fermi sea at the same density. 

For densities for which the interparticle distance becomes comparable to the lattice spacing, lattice effects appear that are not described by the Lieb-Liniger model nor by the effective Luttinger liquid field theory. At integer fillings the BHM supports both superfluid and Mott insulating phases at large $U/J$ \cite{Kuhner1988}. Here we will be exclusively interested in densities below unity (we typically set $n=1/4$), for which the system is always in the superfluid regime. The low-energy spectrum is therefore always well-described by the Bogoliubov approximation in the weakly interacting regime ($\gamma\ll1$) and by free fermions in the strongly interacting limit ($\gamma\gg1$), with an intermediate regime that interpolates between these two limits. At higher energies, lattice-specific excitations appear, which we will discuss in the next subsection.

\subsection{Dynamic structure factor}
\label{subsec:dsf}

In the next section, we will consider an impurity interacting with the superfluid via density-density interactions. This means that, at the second order in perturbation theory, the density-density response function of the bath enters. For this reason, we devote this subsection to the study of the dynamic structure factor (DSF) of the superfluid, which is equivalent to the imaginary part of the density-density response function.

The DSF quantifies the probability to excite a density fluctuation by an external probe that couples to the density
\begin{align}
S(q,\omega) &= 2\, \mathrm{Re} \int_0^\infty dt \, e^{i \omega t} 
{}_b \bra{\Psi_0} \delta\hat{\rho}_{-q}(t) \delta\hat{\rho}_{q}(0) \ket{\Psi_0}_b,
\end{align}
where $\ket{\Psi_0}_b$ is the bath ground state, and where we introduced the Fourier component of the density operator at momentum $q$
\begin{align}
    \hat{\rho}_q(0) = \sum_j \e^{iqj} \hat{n}_j = \sum_k \hat{b}_{k+q}^\dagger\hat{b}_{k},
\end{align}
and its time-evolved version
\begin{align}
    \hat{\rho}_q(t) = e^{i\hat{H}_bt} \hat{\rho}_q(0) e^{-i\hat{H}_bt}.
\end{align}
Here $\delta \hat \rho_q =\hat \rho_q - {}_b\bra{\Psi_0} \hat \rho_q \ket{\Psi_0}_b$.
In the Lehmann representation, the DSF is written as
\begin{equation} \label{eq:dsf_lehmann}
    S(q,\omega) =  2\pi \sum_n\delta(\omega-\omega_n) |{}_b\bra{q,n} \delta\hat{\rho}_{q} \ket{\Psi_0}_b |^2,
\end{equation}
where $\ket{q,n}_b$ denote the charge-neutral excitations of the bath with momentum $q$ and excitation energy $\omega_n=E_n^{(b)}-E_0^{(b)}$ on top of the bath ground state $E_0^{(b)}$. In other words, the DSF contains information about the spectrum of the neutral collective excitations, with a weight representing their excitability upon a density perturbation.

\begin{figure}[h!]
    \centering
    \includegraphics[width=\linewidth]{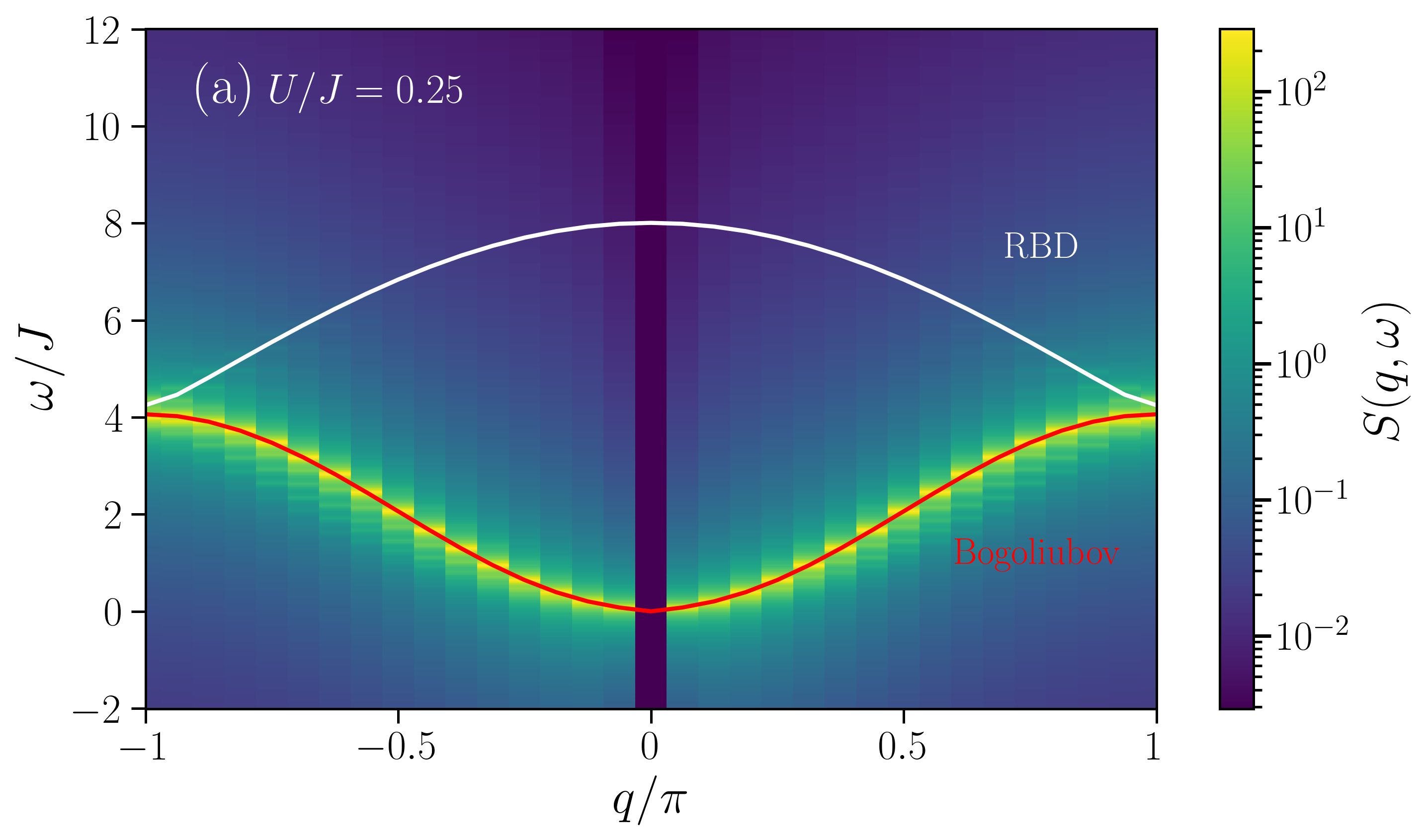}
    \includegraphics[width=\linewidth]{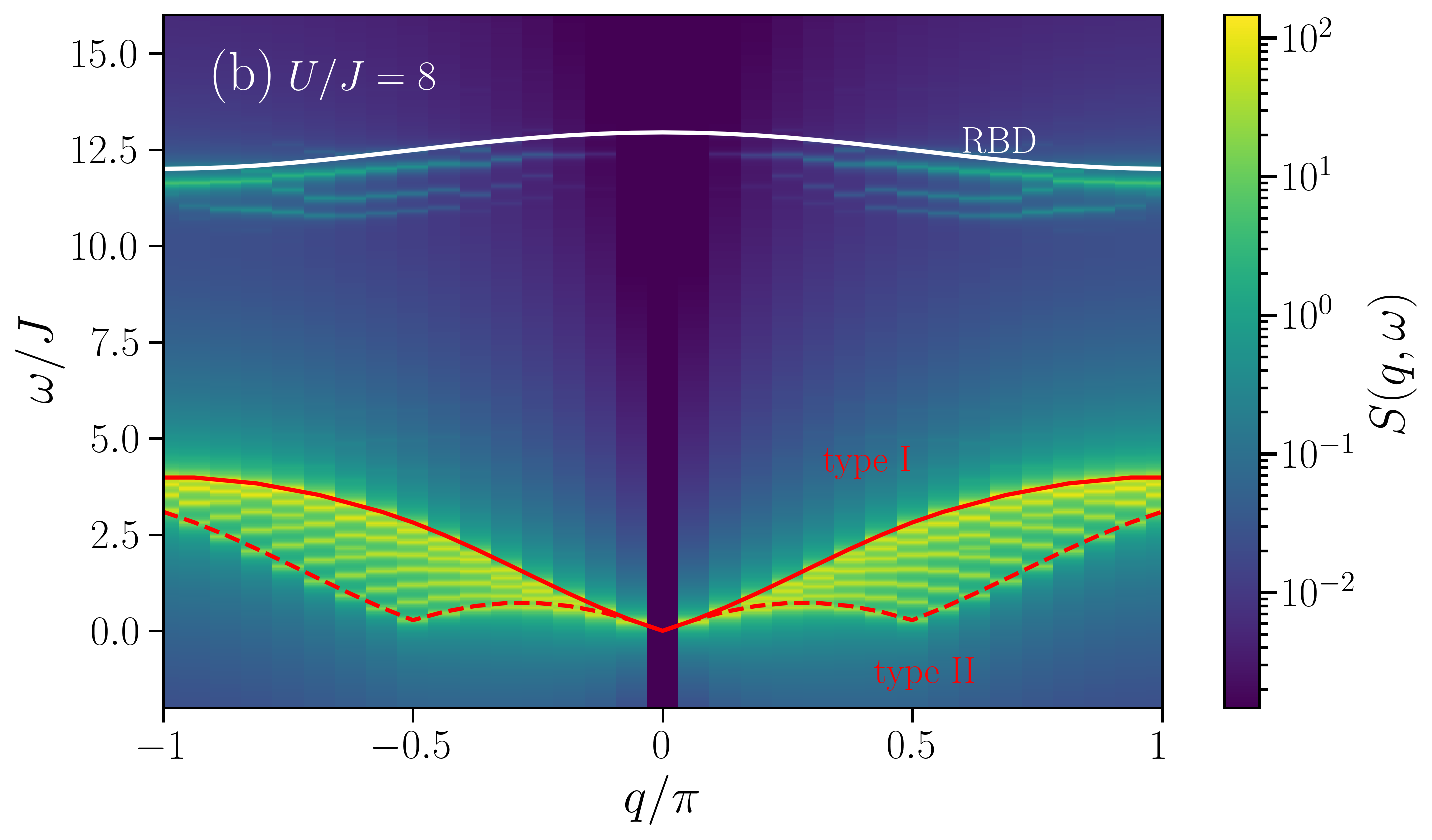}
    \caption{The dynamic structure factor of the Bose-Hubbard model at density $n=1/4$ in the weakly ($U/J=0.25$ and $\gamma=0.5$, panel (a)) and strongly ($U/J=8$ and $\gamma=16$, panel (b)) interacting regimes. The solid red line in (a) corresponds to the Bogoliubov prediction for the collective excitations and describes well the weakly interacting regime. The solid and dashed red lines in (b) represent instead type I and II excitations, respectively; they were computed in the Tonks-Girardeau limit $U/J \to \infty$, using Eqs.~(\ref{eq:eIq}) and~(\ref{eq:eIIq}), and correspond to particle-hole excitations out of a Fermi sea. The white line indicates the dispersion of the repulsively bound doublon, as computed at the two-body level in Eq.~(\ref{eq:E_RBD}). The results were obtained with ED on a system of size $(L,N)=(32,8)$.}
    \label{fig:DSF}
\end{figure}

We have computed the DSF using exact diagonalization both in the weakly interacting and the strongly interacting regimes for a system of $L=32$ sites and $N=8$ bosons, and we show the results in Fig.~\ref{fig:DSF}. 

In the weakly interacting regime ($U/J=0.25$, Fig.~\ref{fig:DSF}(a)), we observe that the DSF is dominated by the Bogoliubov quasiparticle mode (see Sec.~\ref{subsec:chevy}). For strong boson-boson interactions ($U/J=8$, Fig.~\ref{fig:DSF}(b)), the DSF exhibits a  particle-hole continuum characteristic of fermionic systems, consistent with the TG regime and the boson-fermion mapping~\cite{Girardeau1960}. Since we are dealing with a system of finite size, such a continuum manifests itself as a dense set of closely spaced lines.

In the TG regime $\gamma \gg 1$, the many-body excitations can be constructed by promoting a particle from inside the Fermi sea to a state above it, creating a particle-hole excitation of momentum $q$. In 1D, the type I and type II branches of the excitation spectrum are then obtained as
\begin{align}
\epsilon_{\text{I}}(q) &= \max_{|k|\le k_F, |k+q|>k_F} \big(\epsilon_{k+q} - \epsilon_{k}\big), \label{eq:eIq} \\
\epsilon_{\text{II}}(q) &= \min_{|k|\le k_F, |k+q|>k_F} \big(\epsilon_{k+q} - \epsilon_{k}\big), \label{eq:eIIq}
\end{align}
with $k_F = \pi n$ the Fermi momentum. They are indicated by the solid and dashed red lines in Fig.~\ref{fig:DSF}, respectively. The type II branch has local minima at $q=\pm 2k_F$, corresponding to a particle-hole excitation across the Fermi surface. Notice that $\epsilon_{\text{II}}(2k_F)$ tends to zero in the thermodynamic limit $L\to\infty$.

In Fig.~\ref{fig:DSF}(b), we see the emergence of a higher-energy branch. This feature can be understood by analyzing the two-boson problem in vacuum. In this case, the spectrum consists of a two-body scattering continuum and of a sharp branch corresponding to a repulsively bound doublon (RBD) state~\cite{Winkler2006}. The existence of this doublon branch is a genuine lattice effect and its dispersion
\begin{equation}
E_{\text{RBD}}(q)/J = 4 + \sqrt{\left(\frac{U}{J}\right)^2 + 16\cos^2\left(\frac{q}{2}\right)},
\label{eq:E_RBD}
\end{equation}
indicated by the white line in Fig.~\ref{fig:DSF}, follows from solving the Lippmann-Schwinger equation for two bosons. At total momentum $q=\pi$, the kinetic energy in the relative frame cancels out, and the doublon wavefunction consists of two bosons sitting exactly on the same site and at energy $U + 4J$. The doublon states persist for any repulsive interaction and when more bosons are added. Since the number of virtual double occupancies in the ground state is reduced when repulsion is increased, the oscillator strength of the doublon line fades away at large $U/J$ (not shown). Repulsively bound states involving a larger number of bosons lie even higher in energy and their weights are strongly suppressed.

\subsection{The impurity}
\label{subsec:impurity}

In this work, we are interested in the dressing of a single impurity by the superfluid bath.
For concreteness, we assume that the bare impurity follows the same free Hamiltonian as the bath particles,
\begin{equation}
    \hat{H}_i = - J\sum_j(\hat{c}_{j+1}^\dagger\hat{c}_j +\hat{c}_{j}^\dagger\hat{c}_{j+1} -2\hat{c}_{j}^\dagger\hat{c}_{j} ),
\end{equation}
where $\hat{c}_j$ is the impurity annihilation operator at site $j$. We denote the impurity dispersion by $e_k =2J(1-\cos k)$. We remark that, as long as a single impurity is considered, its statistics are irrelevant. 

The total Hamiltonian of the bath and the impurity is given by
\begin{equation}
    \hat{H} = \hat{H}_b \otimes \hat{\one}_i + \hat{\one}_b \otimes \hat{H}_i + \hat{H}_{\textmath{bi}} ,
\end{equation}
where the on-site interactions between bath particles and the impurity are described by
\begin{equation}
    \hat{H}_{\textmath{bi}} = g\sum_j \hat{a}^\dagger_j\hat{a}_j\hat{c}^\dagger_j\hat{c}_j.
    \label{eq:density-density}
\end{equation}
Note that we have explicitly introduced subscripts for the bath and impurity subsystems for later use. The impurity-boson coupling strength $g$ introduces two new dimensionless scales in the problem: $g/J$ which determines the binding radius of the impurity-boson bound state, and 
\begin{equation} \label{eq:eta}
 \eta =\left|\frac{U}{g}\right|,
\end{equation}
which regulates the competition between boson-boson repulsion and boson-boson clustering mediated by the impurity. For this reason, $\eta$ plays a central role in the formation of bound states between the impurity and the bath particles. Notice that the density-density Hamiltonian term in Eq.~\eqref{eq:density-density} differs from the coupling originally introduced by Fr\"ohlich~\cite{Fröhlich01071954} to describe electron dressing by a phononic bath, which is in the form $\propto (\hat{a}+\hat{a}^\dagger)\hat{c}^\dagger\hat{c}$, and is known as the Holstein model on a lattice~\cite{Holstein1959}. These two interactions yield similar physics in the case where both  the bosons and the impurity are weakly interacting, that is $\gamma \ll 1$ and $\eta \gg 1$ \cite{Grusdt2017}. See also the Bogoliubov expansion in
Eq.~\eqref{eq:bogoliubov-density}.

The injection spectrum of the impurity is quantified by the polaron spectral function 
\begin{align}
A(q,\omega) &= 2\, {\rm Re} \int_0^\infty dt \, e^{i \omega t} \bra{\Psi_0} \hat{c}_q(t) \hat{c}_{q}^\dagger(0) \ket{\Psi_0},
\end{align}
where $\ket{\Psi_0}$ is the tensor product of the bath ground state with the impurity vacuum
\begin{equation}
    \ket{\Psi_0} = \ket{\Psi_{0}}_b \otimes \ket{0}_i \;.
\end{equation}
In the Lehmann representation, the polaron spectral function reads
\begin{equation}
    A(q,\omega) =  2\pi\sum_n\delta(\omega-\omega_n) |\bra{q,n} \hat{c}_{q}^\dagger \ket{\Psi_0} |^2,
    \label{eq:A_qw}
\end{equation}
where $\ket{q,n}$ indicates the many-body polaron state with total momentum $q$ and energy $\omega_n$. In practice, when plotting $A(q,\omega)$, the delta functions appearing in the sum will be replaced by Lorentzians of width $\Gamma$.

\section{Methods}
\label{sec:methods}

In this section, we review the techniques that we use to analyze the polaron properties, namely exact diagonalization (Sec.~\ref{subsec:ed}), the polaron entanglement spectrum (Sec.~\ref{subsec:method_ent}), and the Chevy variational ansatz on top of the Bogoliubov approximation for the bath (Sec.~\ref{subsec:chevy}). 

\subsection{Exact diagonalization}
\label{subsec:ed}

In order to access the polaron spectral function $A(q,\omega)$, we primarily use exact diagonalization (ED) on finite systems. This choice is essential for the questions addressed here. Quantum Monte Carlo methods can reach substantially larger systems for equilibrium observables~\cite{Dagotto1994}, but obtaining real-frequency spectra requires an ill-conditioned analytic continuation from imaginary time. By contrast, ED gives direct access to individual eigenstates and their phases and amplitudes. It therefore allows us both to resolve the spectral branches and to construct the polaron entanglement spectrum of a selected polaron eigenstate. 

We implement translation symmetry through a lattice version of the Lee-Low-Pines (LLP) transformation~\cite{LeeLowPines1953}. Let $\hT_b^j$ be the translation operator by $j$ sites of the bath only, allowing us to write the LLP transformation as
\begin{equation}
 \hU_{\rm LLP}=\sum_{j=0}^{L-1} \hT_b^{-j} \otimes \left( \hat{c}_j^\dagger \hat{c}_j  \right) ,
 \label{eq:ULLPpaper}
\end{equation}
which translates the bath into coordinates relative to the impurity position. We can deduce how this transformation acts. For every bath state in the Fock basis $\ket{\vect{n}}_b=\ket{n_0,\dots,n_{L-1}}_b$, we consider the basis state
\begin{equation}
 \ket{q;\vect{n}}=\frac{1}{\sqrt L} \sum_j e^{iqj}  \left( \hT_b^j\ket{\vect{n}}_b \right) \otimes  \left( \hc_j\dag\, \ket{0}_i \right) ,
 \label{eq:QbasisPaper}
\end{equation}
where $q$ is quantized in units of $2\pi/L$ and corresponds to the total conserved momentum. All terms in this sum represent the same bath configuration relative to the impurity, translated to different absolute positions. The LLP transformation in Eq.~\eqref{eq:ULLPpaper} maps these states to the product state
\begin{equation}\label{eq:ULLPstatePaper}
    \hU_{\rm LLP}\ket{q ; \vect{n}} =\ket{\vect{n}}_b\otimes \ket{q}_i ,
\end{equation}
where we have defined the simple impurity momentum states
\begin{equation}
    \ket{q}_i = \hc_q\dag \ket{0}_i = \frac{1}{\sqrt{L}} \sum_j \e^{iqj} \hc\dag_j \ket{0}_i \;.
\end{equation}
For evaluating the matrix elements of the Hamiltonian in this new basis, we first compute the transformed Hamiltonian; term by term, we find
\begin{align}
    \hU_{\LLP} (\hH_b \otimes \hat\one_i ) \hU_{\LLP}\dag &= \hH_b \otimes  \hat\one_i\\
    \hU_{\LLP} ( \hH_{bi} ) \hU_{\LLP}\dag &=  g(\ha_0\dag\ha_0)_b  \otimes \hat\one_i \\
    \hU_{\LLP} ( \hat\one_b \otimes \hH_i ) \hU_{\LLP}\dag &= -J \left( \hT_b \otimes \sum_j \hc_j\dag\hc_{j+1} + h.c. \right) + 2J
\end{align}
This implies that the transformed Hamiltonian is diagonal in $q$,
\begin{equation}
    \bra{q';\vect{n}'} \hH \ket{q;\vect{n}} = \delta_{qq'} \bra{\vect{n'}}\hH_q\ket{\vect{n}} 
\end{equation}
with a $q$-dependent Hamiltonian acting only on the bath states
\begin{equation} \label{eq:HQ}
    \hH_q = \hH_b + g \ha_0\dag\ha_0 - J \left( \e^{iq} \hT_b + \e^{-iq} \hT_b\dag \right)\;+2J.
\end{equation}
Thus applying the LLP transformation and fixing $q$ is exactly equivalent to evaluating the original Hamiltonian in the basis of Eq.~\eqref{eq:QbasisPaper}. The operator $\hat T_b$ is a sparse cyclic permutation of a bath occupation string; for example, $\hat T_b|n_0,\ldots,n_{L-1}\rangle=|n_{L-1},n_0,\ldots,n_{L-2}\rangle$. We can therefore implement this transformed Hamiltonian efficiently.
One can note that we recover the LLP transformation in the continuum by identifying
\begin{align}
    \hat T_b = e^{-i\hat P_b},
\end{align}
where $\hat P_b=\sum_k k\hat b_k^\dagger \hat b_k$. The kinetic energy of the impurity in the LLP frame is $-2J\cos(q-P_b)+2J$ as expected.

For evaluating the spectral function, we first find the ground state of the bath $\ket{\Psi_0}_b$ for a given value of $U$ using an iterative eigensolver. Next, we construct the bare impurity state with momentum $q$, and transform it into the LLP basis (since the bath ground state is translation invariant, this transformation is trivial). Next, we approximate the spectral function by constructing a Krylov subspace with the transformed Hamiltonian $\hH_q$ [Eq.~\eqref{eq:HQ}], starting from this bare impurity state
\begin{equation}
    \{ \ket{\Psi_0}_b , \hH_q \ket{\Psi_0}_b , \hH_q^2 \ket{\Psi_0}_b, \dots \}
\end{equation}
and compute the spectral function $A(q,\omega)$ as a continued fraction \cite{Dagotto1994, Senechal2010}. We explain the algorithm implemented in Appendix~\ref{app:normalized_lanczos}.

\subsection{Correlation functions of polaron states}

A further analysis of the resonances in the polaron spectrum is performed by analyzing the polaron wavefunctions that correspond to selected branches in the polaron spectral function $A(q,\omega)$. Using exact diagonalization, we target certain polaron states $\ket{q,n}$ with specific momentum and energy in an iterative eigensolver for the bath-impurity system. In practice, for targeting a given branch in the spectral function, we define an energy window around the branch and select the state with the largest oscillator strength within this window. 

Given a polaron state $\ket{q,\bar{n}}$, to gain insight into the nature of the many-body states and connect them to two- and three-body bound states, we will look at the three-body correlation function
\begin{multline} \label{eq:g3}
    g^{(3)}(r,r') = \frac{1}{L} \sum_{j} \bra{q,\bar{n}} \hat c_j^\dagger \hat c_j\pdag \hat n_{j+r} \hat n_{j+r'} \ket{q,\bar{n}} \\ - \delta_{r,r'} g^{(2)}(r),
\end{multline}
where
\begin{equation}
    g^{(2)}(r) = \frac{1}{L} \sum_{j} \bra{q,\bar{n}} \hat c_j^\dagger \hat c_j \hat n_{j+r} \ket{q,\bar{n}}.
\end{equation}

\subsection{Polaron entanglement spectrum}
\label{subsec:method_ent}

For weak impurity-boson coupling, perturbation theory predicts that the polaron is predominantly dressed by excitations contributing to the dynamic structure factor (DSF) of the bath, consistent with linear-response theory for a density-coupled impurity (see Appendix~\ref{app:perturbation}). In this picture, the relevant bath modes are those visible in the DSF. For stronger bath-impurity interaction, this picture is expected to break down and the dressing of the polaron can involve bath excitations that are not directly related to the modes that dominate the DSF. More generally, it is an open and challenging question to understand how the bath many-body states that contribute most to the polaron dressing evolve with increasing impurity-boson interaction strength. This question is important also because it determines the accuracy of different approximate approaches for capturing polaron physics at strong bath-impurity coupling. 

To address this question, we introduce the momentum- and energy-resolved polaron entanglement spectrum to identify the bath excitations dressing a selected polaron state. The injection spectrum $A(q,\omega)$ gives the polaron energies and oscillator strengths, determined by the squared overlaps with $\hat c_q^\dagger\ket{\Psi_0}$. For a selected polaron eigenstate, the polaron entanglement spectrum resolves its bath components in momentum and excitation energy, providing information about the microscopic structure of the polaron cloud beyond its injection oscillator strength.

The polaron entanglement spectrum is extracted as follows. A generic many-body state $\ket{q,\bar{n}}$ for the bath-impurity system with total momentum $q$ is written, after a Schmidt decomposition, as
\begin{equation}
   \ket{ q,\bar{n} } = \sum_{p} \lambda_{p} \ket{\phi_{p}}_b \otimes \hat c^\dagger_{q-p} \ket{0}_i,
\end{equation}
with $\ket{0}_i$ the impurity vacuum and $\ket{\phi_{p}}_b$ a bath many-body state of total momentum $p$; the weights $\lambda_{p}\geq 0$ are called the Schmidt coefficients. We further decompose the bath momentum states $\ket{\phi_p}_b$ in terms of the eigenstates $\ket{p,m}_b$ of $\hat{H}_{b}$ with corresponding eigenvalues $\omega_{p,m}$, yielding the decomposition
\begin{equation} \label{eq:schmidt}
   \ket{q,\bar{n}} = \sum_{p,m} \lambda_{p,m} \ket{p,m}_b \otimes \hat c^\dagger_{q-p} \ket{0}_i.
\end{equation}
We define the polaron entanglement spectrum 
\begin{equation}
    \mathcal{E}(p,\omega_B) = 2\pi \sum_m|\lambda_{p,m}|^2 \delta(\omega_B-\omega_{p,m}).
    \label{eq:polaron-entanglement}
\end{equation}
In practice, the coefficients  $\lambda_{p,m}$ can be obtained numerically by projecting the full eigenstate onto product states constructed from impurity momentum eigenstates and bath eigenstates computed independently, for example, via exact diagonalization.

The coefficients $\lambda_{p,m}$ define a momentum- and energy-resolved decomposition of the polaron state, which can be organized as an entanglement spectrum between impurity and bath sectors.  The resulting distribution $|\lambda_{p,m}|^2$ provides direct insight into how the total momentum and energy of the polaron are partitioned between the impurity and bath excitations, without relying on any perturbative approximation.

\subsection{Bogoliubov-Chevy approximation}
\label{subsec:chevy}

In the regime of weak interactions ($\gamma \ll 1$), we expect that the Bogoliubov approximation yields a good description of the bath. In that case, and assuming a uniform condensate, the bosons are effectively mapped onto a set of free Bogoliubov quasiparticles described by the operators $\hat{\gamma}_k$, related to the original boson operators through
\begin{align}
    \hat{b}_0 = \sqrt{L n_0}, \qquad \hat{b}_k = u_k\hat{\gamma}_k + v_k \hat{\gamma}_{-k}^\dagger \ \ (k \neq 0)  \;,
\end{align}
where $n_0$ is the condensate density and the Bogoliubov coefficients fulfill $u_k^2 - v_k^2 = 1$. The physical density is given by
\begin{equation}
n = n_0 + \frac{1}{L}\sum_{k \neq 0} |v_k|^2,
\end{equation}
which diverges for an infinite system, making the condensate fraction vanish. The effective Hamiltonian for the bath becomes then
\begin{align}
    \hat{H}_{\textmath{b,eff}} = \sum_{k  \neq 0} \omega(k) \hat{\gamma}_k^\dagger\hat{\gamma}_k,
\end{align}
with the usual Bogoliubov dispersion relation
\begin{align}
    \omega(k) = \sqrt{e_k(e_k + 2Un)} \;,
\end{align}
where the low-energy modes are massless and higher energy modes are particle-like. Within this Bogoliubov approximation of the bath Hamiltonian, the ground state is the Bogoliubov vacuum $\ket{0}_B$ (defined by $\hat{\gamma}_k\ket{0}_B=0$), whereas the low-energy excitations are obtained by acting with the creation operators
\begin{equation} \label{eq:bogo_exc}
    \hat{\gamma}_k^\dagger \ket{0}_B, \qquad \hat{\gamma}_{k_1}^\dagger \hat{\gamma}_{k_2}^\dagger \ket{0}_B, \qquad \dots
\end{equation}
with excitation energies $\omega(k)$, $\omega(k_1)+\omega(k_2)$, etc.

Making use of this approximation, we express the impurity-boson interaction term in terms of the Bogoliubov modes, yielding the effective Hamiltonian for the bath-impurity interaction term
\begin{equation}
    \hat{H}_{bi,\eff} = g \sum_j \hat{h}_j \; \hat{c}_j^\dagger\hat{c}_j
\end{equation}
with 
\begin{align}
\hat{h}_j &=  n \nonumber \\
    & \quad  + \sqrt{\frac{n_0}{L}} \sum_k e^{ikj}(u_k + v_k) (\hat{\gamma}_k + \hat{\gamma}_{-k}^\dagger  )  \nonumber \\
    & \quad + \frac{1}{L}\sum_{k,q} e^{i(k-q)j} (u_q u_k +v_k v_q ) \hat{\gamma}_q^\dagger\hat{\gamma}_k \nonumber \\
    & \quad + \frac{1}{L}\sum_{k,q}\Big( e^{i(k+q)j}u_k v_q  \hat{\gamma}_k\hat{\gamma}_q + \hermconj  \Big).
    \label{eq:bogoliubov-density}
\end{align}
The first term corresponds to the mean-field shift proportional to the bath density; the second one is the Fr\"ohlich term, which describes the scattering of a Bogoliubov excitation into or out of the condensate. In the weak impurity-boson coupling regime, this term provides the dominant contribution to polaron formation. For stronger interactions, the third and fourth terms  must also be included, as they describe processes in which the impurity acts as a scattering center between two Bogoliubov excitations.

To address polaron formation, the Bogoliubov approximation is supplemented with the Chevy approach~\cite{Chevy2006, Li2014}, which truncates the polaron wavefunction and limits the number of bosons that can accumulate around the impurity. Using translational symmetry, we work in the sector of total momentum  $q$, where the Bogoliubov-Chevy (BC) wavefunctions can be written as
\begin{align}
    \ket{\psi^{BC}_q} &= \psi^q \hat{c}_q^\dagger \left( \ket{0}_B\otimes\ket{0}_i \right) \nonumber \\
    & \quad + \sum_{k_1} \psi_{k_1}^q \hat{c}_{q-k_1}^\dagger \hat{\gamma}_{k_1}^\dagger \left( \ket{0}_B\otimes\ket{0}_i \right) \nonumber\\
    & \quad + \frac{1}{\sqrt{2}}\sum_{k_1,k_2} \psi_{k_1,k_2}^q\hat{c}_{q-k_1-k_2}^\dagger \hat{\gamma}_{k_1}^\dagger \hat{\gamma}_{k_2}^\dagger \left( \ket{0}_B\otimes\ket{0}_i \right) \nonumber \\
    & \quad + \dots \; .
    \label{eq:chevy}
\end{align}
This expression is interpreted as a variational wavefunction, with the parameters $\{\psi^q,\psi^q_{k_1},\psi^q_{k_1,k_2},\dots\}$, with respect to the effective Hamiltonian
\begin{equation}
    \hat{H}_{\eff} = \hat{H}_{b,\eff}\otimes \hat{\one}_i + \hat{\one}_b \otimes \hat{H}_{\textmath{i}} + \hat{H}_{bi,\eff} \;.
\end{equation}
Since the variational ansatz is linear in the parameters, applying the variational principle leads to an eigenvalue problem, the solution of which gives us a set of energies $\omega_{BC,n}$ and associated wavefunctions. Within this Bogoliubov-Chevy approximation, the polaron spectral function is then given by
\begin{equation}
    A^{BC}(q,\omega) = 2\pi\sum_i \delta(\omega-\omega_{BC,i}) \left| \psi^{q(i)} \right|^2,
\end{equation}
where $i$ enumerates the BC eigenstates. In practice, the variational BC wavefunctions are truncated up to a given order in the number of Bogoliubov quasiparticles; in this work, we will consider first- and second-order BC approximations.

Note that the Bogoliubov-Chevy wavefunction in Eq.~(\ref{eq:chevy}) already takes the form of a Schmidt decomposition [Eq.~(\ref{eq:schmidt})] corresponding to a bipartition of the system between bath and impurity subsystems. Within this approximation, the polaron entanglement spectrum for a BC wavefunction of total momentum $q$ is therefore given by
\begin{align}
    & \mathcal{E}^{BC}(p,\omega_B) = 2\pi|\psi_q|^2\delta_{p,0}\delta(\omega_B) \nonumber \\
    & \qquad + 2\pi |\psi_{p}^q|^2 \delta(\omega_B-\omega(p)) \nonumber \\
    & \qquad + 2\pi \sum_{k_1} |\psi_{k_1,p-k_1}^q|^2 \delta(\omega_B-\omega(k_1)-\omega(p-k_1)) \nonumber \\
    & \qquad + \dots \;.
\end{align}
This form again confirms the interpretation of the entanglement spectral function as characterizing the dressing of the polaron with the modes of the bath.

\section{Results for the polaron spectral function}
\label{sec:polaron_sec}

In this section we analyze the polaron spectral function of the one-dimensional bosonic lattice gas in the superfluid phase in detail. We first discuss its generic features for a representative point as obtained from ED [Sec.~\ref{sec:spectral_function_generic}]; then we investigate the dependence on the bath interaction strength $U$ [Sec.~\ref{sec:spectral_function_bath_interaction}] and on the impurity-boson strength $g$ [Sec.~\ref{sec:spectral_function_impurity_boson}].

\begin{figure}
    \centering
    \includegraphics[width=\linewidth]{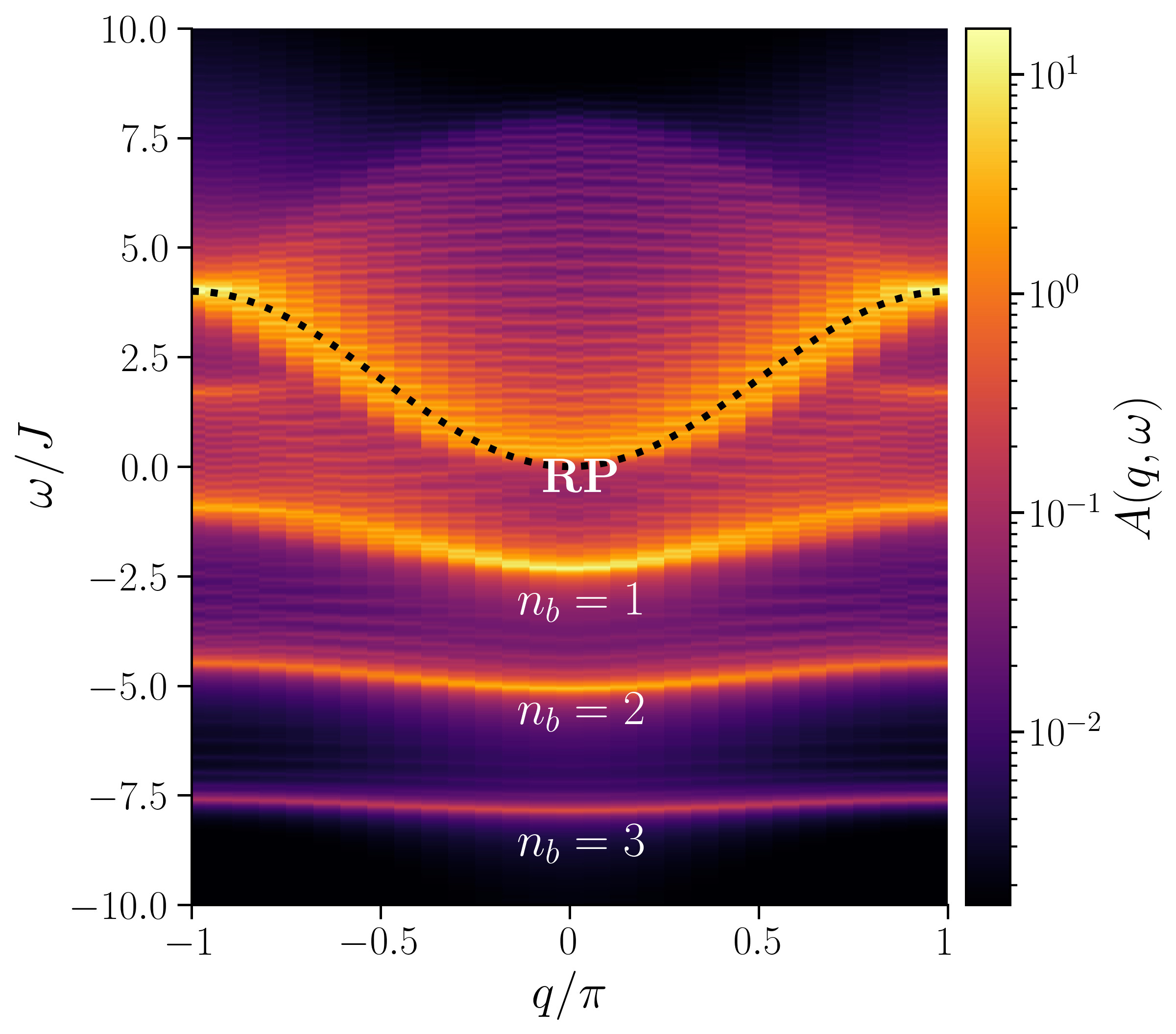}
    \caption{Polaron spectral function $A(q,\omega)$ in a bath with interaction strength $U/J=0.25$ and filling $n=1/4$ and bath-impurity interaction strength $g/J=-5$. The first branch corresponds to the repulsive polaron (RP) and the other branches $n_b$ label the multi-boson bound states. The dotted line is the free impurity dispersion. The spectral function was obtained from ED with $(L,N)=(28,7)$ and a Lorentzian broadening of $\Gamma/J=0.05$.}
    \label{fig:polaron_spec}
\end{figure}

\begin{figure*}[t]
    \centering
     \includegraphics[width=\textwidth]{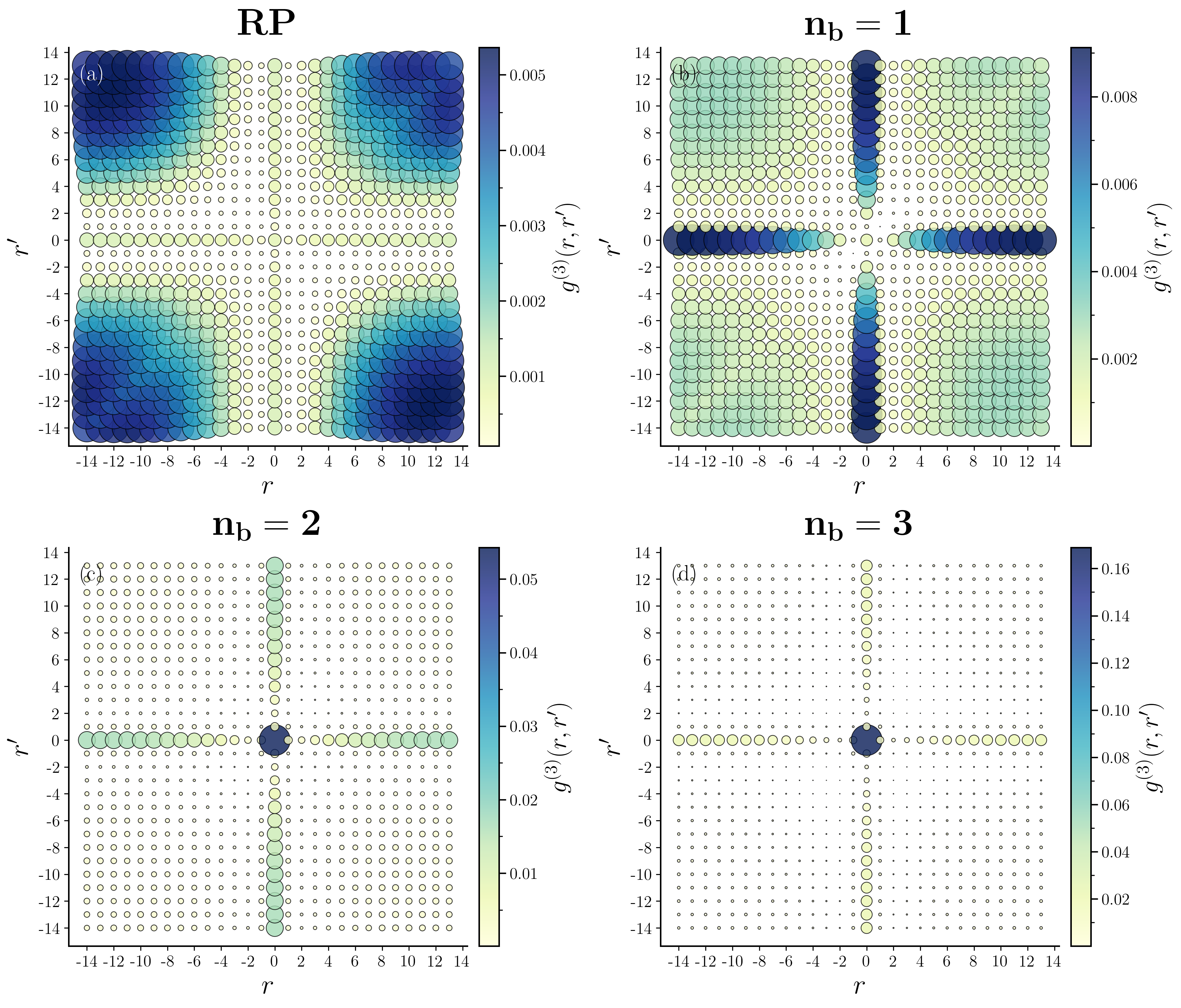}
    \caption{(a-d) Three-body correlation function $g^{(3)}(r,r')$ for the repulsive polaron and the $n_b=1,2,3$ bound-state branches labeled in Fig.~\ref{fig:polaron_spec}, at $L=28$, $N=7$, $U/J=0.25$, and $g/J=-5$. The states were obtained in the LLP bath basis using $M=1000$ Lanczos Krylov vectors. Color and marker area scale with the correlation value.}
    \label{fig:polaron_g3}
\end{figure*}

\subsection{Generic features}
\label{sec:spectral_function_generic}

Figure~\ref{fig:polaron_spec} shows the momentum-resolved spectral function $A(q,\omega)$, defined in Eq.~(\ref{eq:A_qw}), of a mobile impurity with attractive impurity-boson interactions ($g/J=-5$). The bath is the Bose-Hubbard model in the weakly interacting regime ($U/J=0.25$) at density $n=1/4$. We observe that the spectrum exhibits several branches arising from the dressing of the impurity by the Bose gas. Let us describe the different branches one by one.

At positive energies, we observe a broad branch that resembles the bare impurity dispersion; because of the interactions with the bath it is blue-shifted and broadened. This branch is commonly referred to as the {\em repulsive polaron} (RP) line~\cite{Massignan2011}. The RP line forms the lower edge of a scattering continuum, which in finite-size ED calculations is signaled by the proliferation of discrete lines. The presence of the repulsive polaron arises from the fact that, in the impurity-boson two-body scattering problem, the scattering at low positive energy is characterized by a positive scattering length, even if the microscopic interaction $g$ is negative~\cite{Sakurai2020}. In other words, at the repulsive polaron energies, the impurity is effectively repelled by the bosons. We also point out a weak spectral feature appearing at momenta $q \simeq \pi$ below the RP line, which we attribute to lattice effects. Further insight into this state is provided in Sec.~\ref{sec:entanglement}.

At negative energies, we see three weakly dispersive lines, which we label by $n_b=1,2,3$. The $n_b$-th line, starting from the top, originates from the ``in vacuum'' bound state of the impurity with $n_b$ bosons, dressed by the other $N-n_b$ bosons; these branches are often classified as {\em attractive polaron} (AP) states. For non-interacting bosons, the number of bound states would diverge ($n_b\to\infty$) in the thermodynamic limit and the Bose polaron becomes unstable. However, it is known that the bath interactions stabilize the polaron \cite{Grusdt2017,Schmidt2022} implying that the polaron spectrum is bounded from below and only a finite number of attractive polaron states are found. Moreover, we observe a rapid decay of the oscillator strength as $n_b$ increases. 

In order to further analyze the nature of the different lines, Fig.~\ref{fig:polaron_g3}(a-d) shows the three-body correlation function $g^{(3)}(r,r')$ [Eq.~\eqref{eq:g3}] for the four brightest branches, which we identified as the repulsive polaron and the $n_b=1$, $n_b=2$ and $n_b=3$ attractive polaron states, respectively. In the repulsive polaron state (panel (a)), we observe that the bosons avoid the impurity, consistent with the effectively repulsive impurity-boson interactions at positive energy. Interestingly, we observe a slight asymmetry of the correlation function around the origin, suggesting that the bath bosons feel an effective attraction in the vicinity of the impurity. In panel (b), the three-body correlation function of the $n_b=1$ state is reported. The cross-shaped correlation function shows that there is a large probability of finding one boson at the same position as the impurity. For the $n_b=2$ and $n_b=3$ states in panels (c) and (d), the impurity is bound to two and three bosons, and the cross pattern is still visible and accounts for the unbound bosons.

\begin{figure}[h!]
    \centering
 \includegraphics[width=0.99\linewidth]{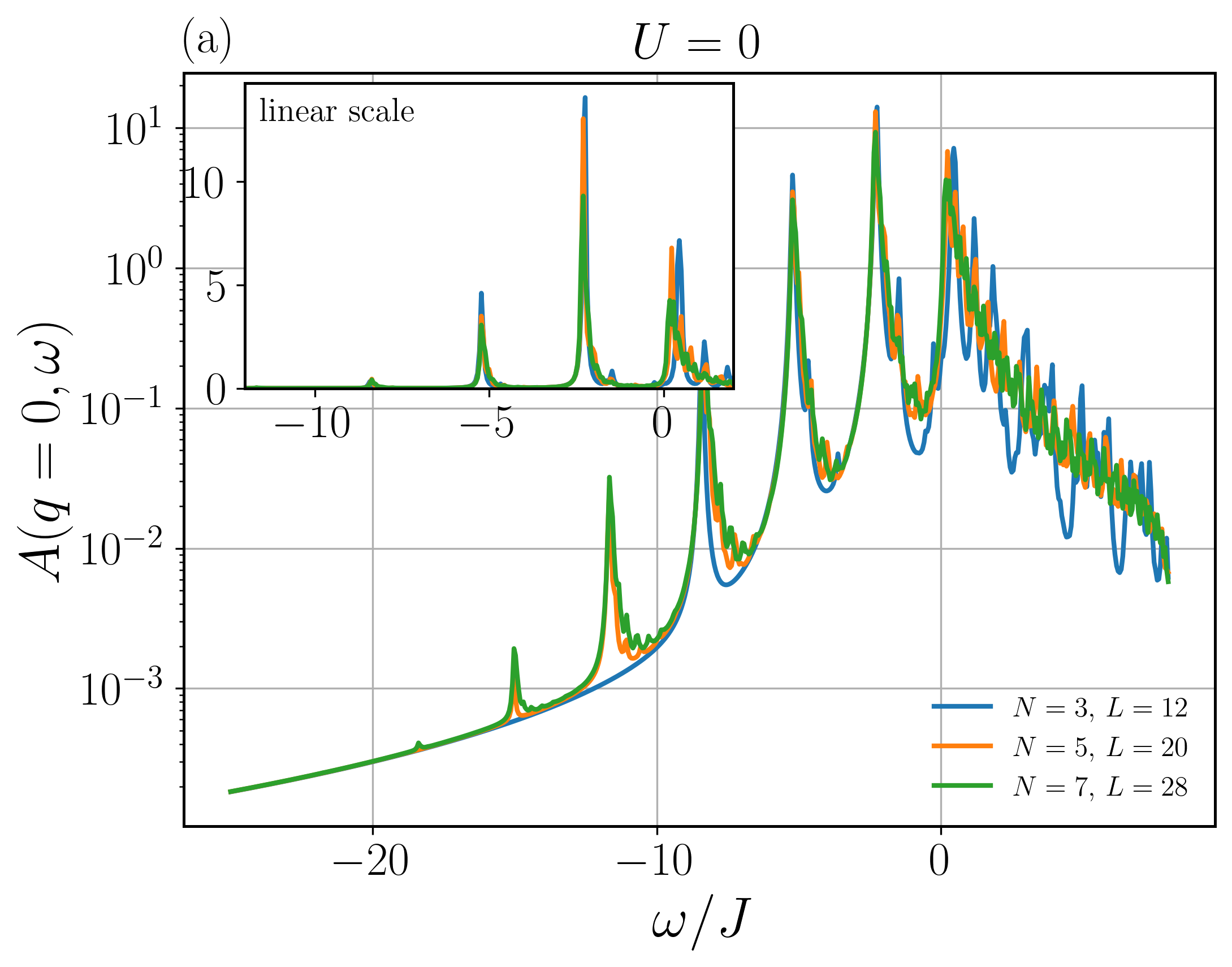}
    \includegraphics[width=0.99\linewidth]{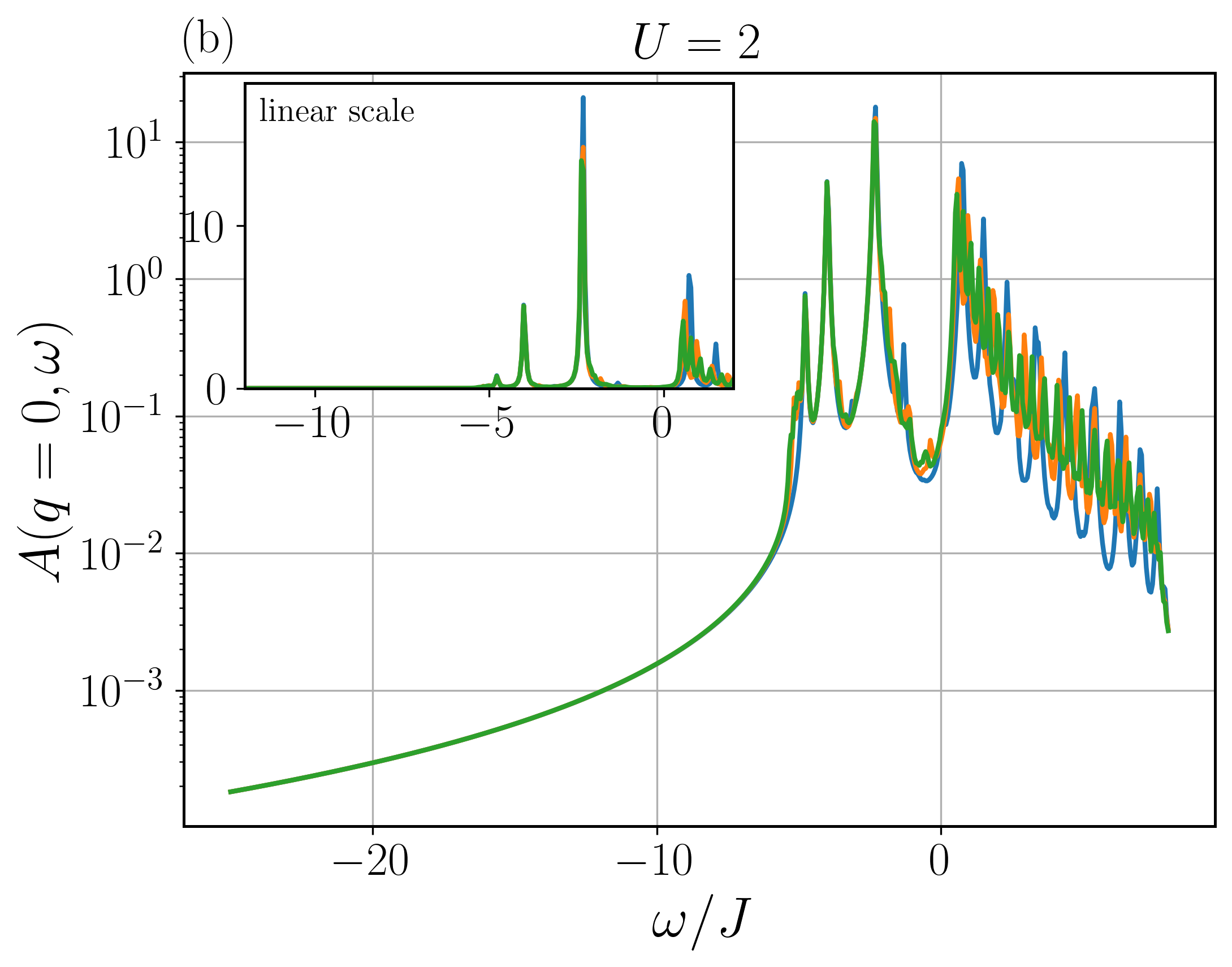}
    \caption{Polaron spectral function at zero total momentum for $g = -5J$ and at a bath interaction strength $U=0$ (top panel (a)) and $U=2J$ (bottom panel (b)) and density $n=1/4$, obtained by ED with increasing system size.}
    \label{fig:peaks}
\end{figure}

Finally, let us look at the lineshapes of the different polaron modes in more detail, and investigate their convergence as we increase system size. In Fig.~\ref{fig:peaks} we have plotted the cut of the polaron spectral function at momentum $q=0$ for three different system sizes with fixed density $n=1/4$. Panel (a) is for non-interacting bosons $U=0$, while in panel (b) we consider intermediate boson-boson interaction strength $U/J=2$. We use a logarithmic scale for the main plots, while the insets contain the same spectrum, but in linear scale.

As anticipated, in the $U=0$ case we observe that the number of bound state branches is given by the number of bosons in the system. The oscillator strength of the $n_b$-th peak drops exponentially with $n_b$, which is given by the probability of finding $n_b$ nearby bosons in the bath. When interactions are turned on, instead, we can distinguish only up to three branches. In both cases, the continuum grows denser as the system size increases and the repulsive branch persists.

The convergence of the lineshapes gives us insight into the quasiparticle nature of the attractive polaron modes. Generically, the quasiparticle nature is expected to break down in one dimension \cite{Imambekov2008, Lamacraft2009}: the lineshape develops power law tails as a consequence of the algebraic decay of correlation functions in the bath that are described by the quasi long-range order. On a practical level, however, the relevance of these tails is limited because a homogeneous broadening is always present in experiments. Similarly, in our numerical simulations we observe that the positions and weights of the peaks converge rapidly as a function of system size. This suggests that the polaron spectral function is predominantly determined by the local properties of the bath and that the long-wavelength properties introduce only small corrections. 
This observation is reminiscent of  the results obtained for an  impurity injected in a thermal Bose gas: across the Berezinskii-Kosterlitz-Thouless transition, the impurity spectrum  reflects the nucleation of vortices but is insensitive to the presence of the algebraic superfluid order~\cite{Comaron2025}.

\subsection{Dependence on bath interaction strength}
\label{sec:spectral_function_bath_interaction}

\begin{figure}
    \centering
    \includegraphics[width = \linewidth]{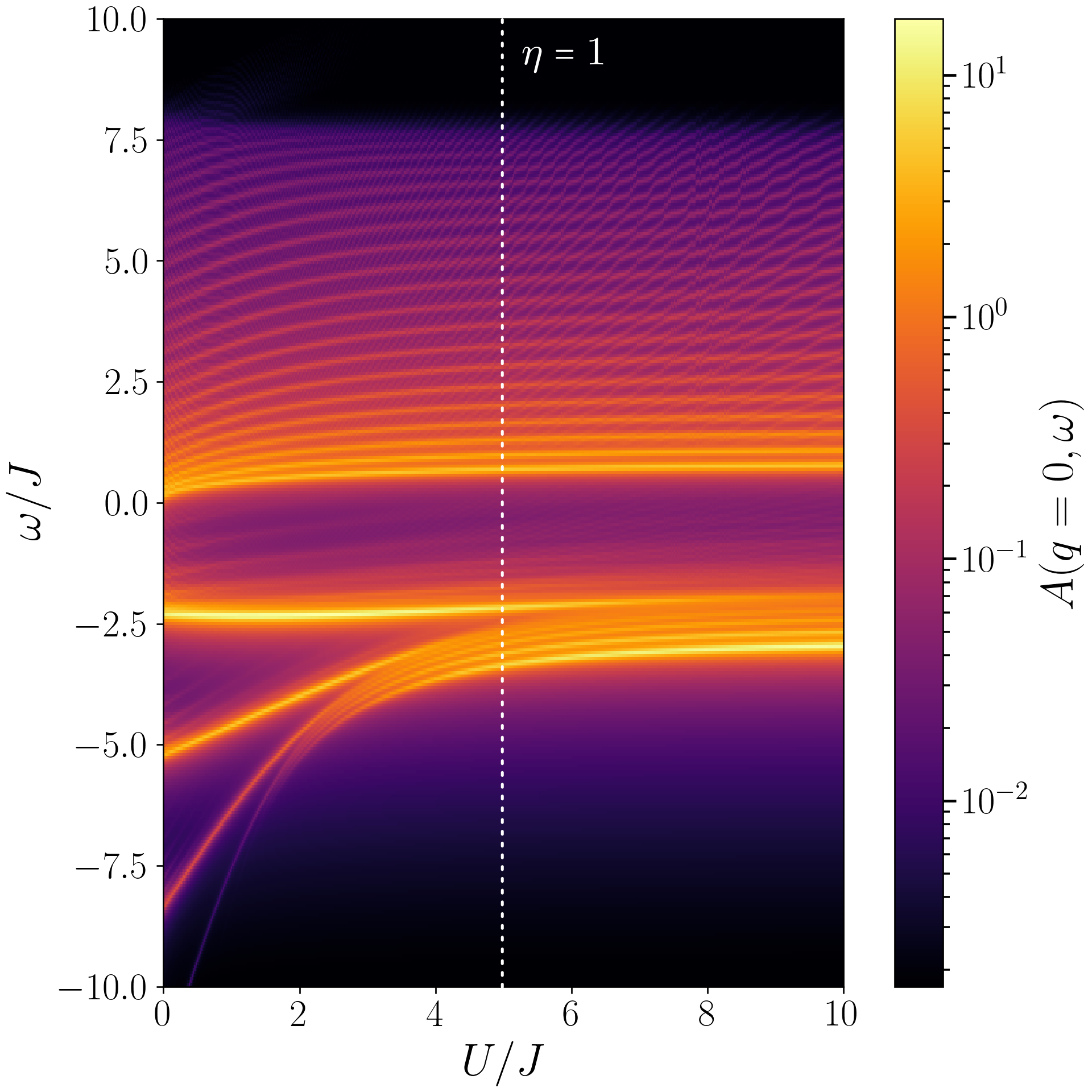}
    \caption{Polaron spectral function at zero momentum as a function of the boson-boson interaction strength $U$ in units of $J$, for $n=1/4$ and $g=-5J$, obtained by ED with $(L,N)=(28,7)$ and a Lorentzian broadening $\Gamma/J=0.05$. }
    \label{fig:spec_vs_U}
\end{figure}

In this subsection, we investigate the effect of the boson-boson interaction strength on the polaron spectral function at zero total momentum. In discussing Fig.~\ref{fig:peaks}, we have already pointed out that interactions bound the spectrum from below, preventing the appearance of deeper and deeper lines for larger $n_b$. Moreover, a large $U$ suppresses long-range correlations and makes the physics more local, resulting in a spectrum less sensitive to system size.

In Fig.~\ref{fig:spec_vs_U}, we investigate the behavior of the spectrum at zero total momentum $A(q=0,\omega)$ as a function of interaction strength $U$, for density $n=1/4$ and $g/J=-5$. The crossover between the small and large $U$ regimes then occurs for $\eta$ [Eq.~\eqref{eq:eta}] of the order of 1.

For small $U$, the lines with large $n_b$, involving multiple interacting bosons, exhibit a strong increase in energy with $U$. The oscillator strength is also progressively transferred to the large $n_b$ lines. At large $U$, bosons behave as effectively hard-core particles and, since we are in one dimension, they can be mapped to fermions. In the TG regime, the spectrum features a single broadened attractive polaron line, which can be interpreted as the bound state of the impurity with a single boson.

\begin{figure}
    \centering
     \includegraphics[width=\columnwidth]{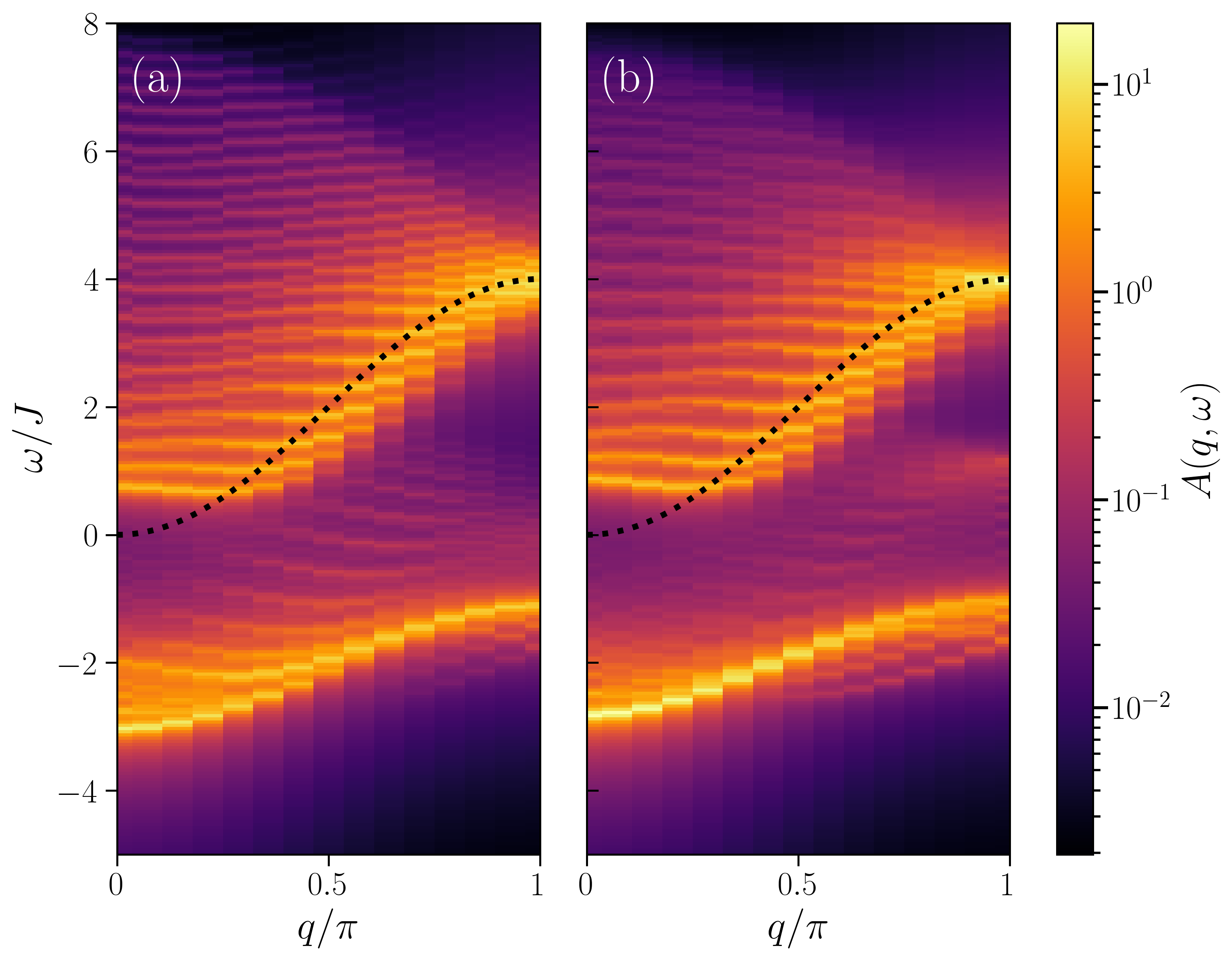}
    \caption{Momentum-resolved polaron spectral function from ED with (a) a bosonic bath at $U/J=8$ and (b) a free-fermionic bath, corresponding to the hard-core limit. For both panels we have $g/J=-5$ with $(L,N)=(28,7)$ and a Lorentzian broadening $\Gamma/J=0.05$. The black dotted line is the free impurity spectrum.}
    \label{fig:fermi_polaron}
\end{figure}

In Fig.~\ref{fig:fermi_polaron}, we compare the momentum-resolved spectrum at $U/J=8$, following the redistribution of spectral weight toward higher-$n_b$ branches, with the exact TG limit $U\to\infty$ (which can be mapped to a free-fermionic bath). In the TG limit, the spectrum coincides exactly with that of the Fermi polaron~\cite{Vashisht2025}. In the strongly interacting regime ($U/J>6$ based on Fig.~\ref{fig:spec_vs_U}), the spectral features are similar to those observed in the hard-core boson limit. Note that the system-size dependence of the bath-interaction scan is examined in Appendix~\ref{app:spec_vs_U_finite_size}.

\subsection{Dependence on impurity-boson strength}
\label{sec:spectral_function_impurity_boson}

\begin{figure}
    \centering
     \includegraphics[width = \linewidth]{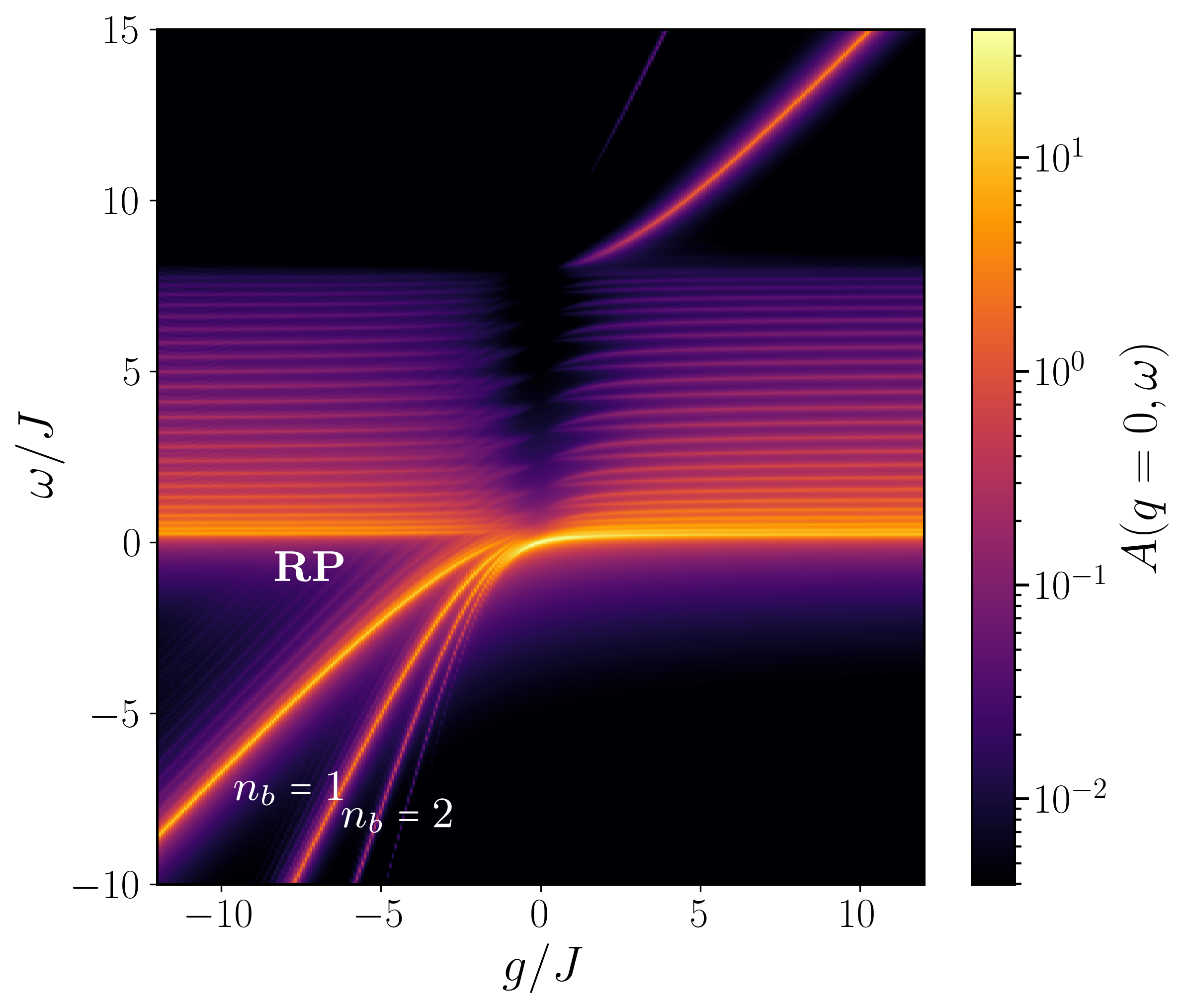}
    \caption{Polaron spectral function at zero momentum across various impurity-boson interaction strengths for bath interaction strength $U/J=0.25$, obtained by ED with $(L,N)=(28,7)$.}
    \label{fig:spec_vs_g}
\end{figure}

Next, Fig.~\ref{fig:spec_vs_g} shows the polaron spectrum as a function of the impurity-boson interaction strength $g$, at zero momentum and density $n=1/4$. On the left, for large negative $g$, the multiboson bound states are deeply bound and their energy goes approximately as $g n_b$. This result is nontrivial because Ref.~\cite{7vdd-8vb4} showed that competition between impurity-boson binding and boson-boson repulsion can lead to level crossings between different polaron branches. The binding radius of the  states also determines their oscillator strength, with larger bound states being brighter. In particular, the repulsive polaron oscillator strength is negligible around $g=0$, where the physics is well approximated by a mean-field shifted impurity. We note that, unlike the three-dimensional continuum Bose polaron, where bound states appear only for sufficiently strong attractive interactions, in 1D and 2D a vacuum bound state exists for arbitrary $g<0$.

When $g>0$, there are instead no states at negative energy, and the ground state, akin to a repulsive polaron, is the dominant line. Nonetheless, multiboson repulsively bound states are enabled by the presence of the lattice. These correspond to the lines at large energy which blueshift roughly linearly with $g$. Finally, we mention that an exact correspondence between the spectrum at $g$ and $-g$ exists at half filling in the TG regime~\cite{Amelio2024insulators}.

\section{Bogoliubov-Chevy approximation and polaron entanglement spectra}
\label{sec:bc_ent}

Let us now gain more insight into the nature of the dressing that is responsible for  the different branches that we have observed in the polaron spectral function in the previous section. We will first assess the accuracy of the Chevy ansatz for the polaron modes within the Bogoliubov approximation for the bath, and afterwards investigate the polaron entanglement spectrum.

\subsection{Bogoliubov-Chevy approximation}
\label{sec:spectral_function_chevy}

\begin{figure}
    \centering
    \includegraphics[width = \linewidth]{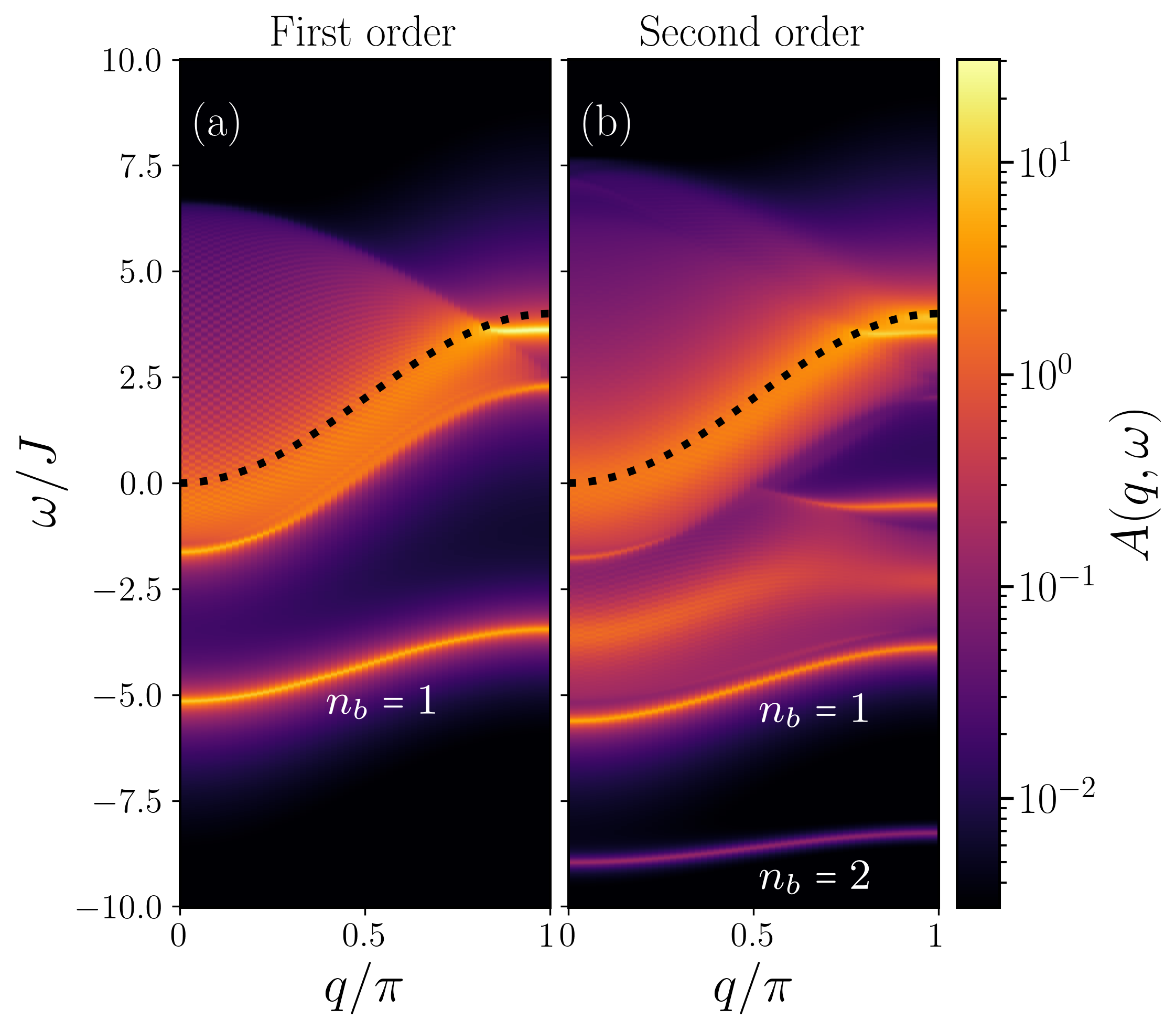}
    \caption{Polaron spectral function within Bogoliubov-Chevy approximation to first order (a) and second order (b) for the parameters $n=0.25$, $U/J=0.25$ and $g/J=-5$, with system size $L=120$. The black dotted line is the free impurity spectrum.}
    \label{fig:Chevy_polaron}
\end{figure}

\begin{figure*}
    \centering
     \includegraphics[width=0.93\textwidth]{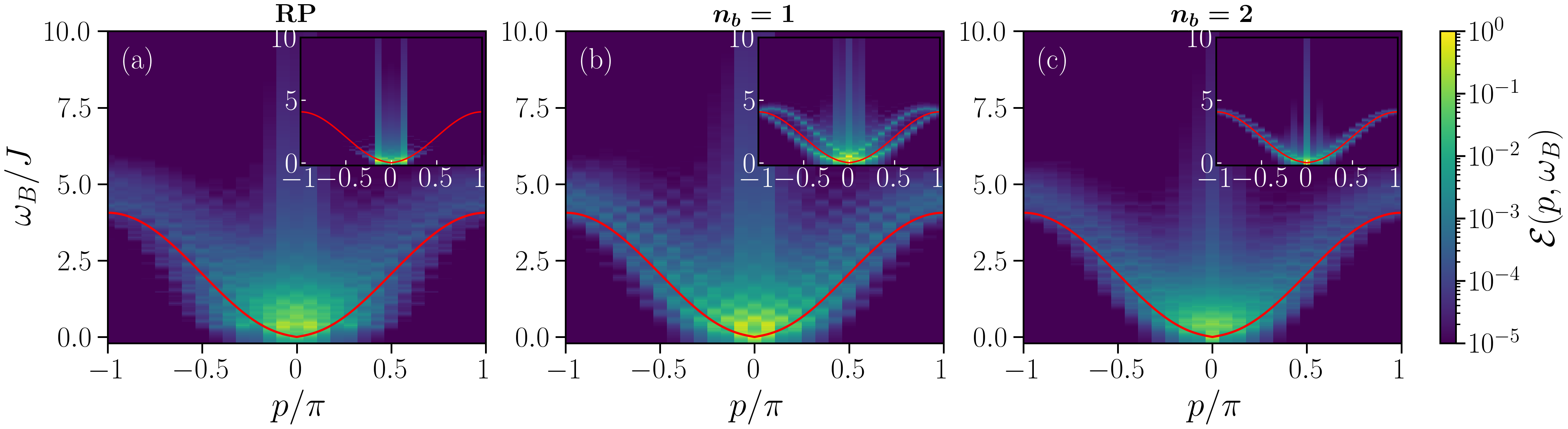}\
    \includegraphics[width=0.93\textwidth]{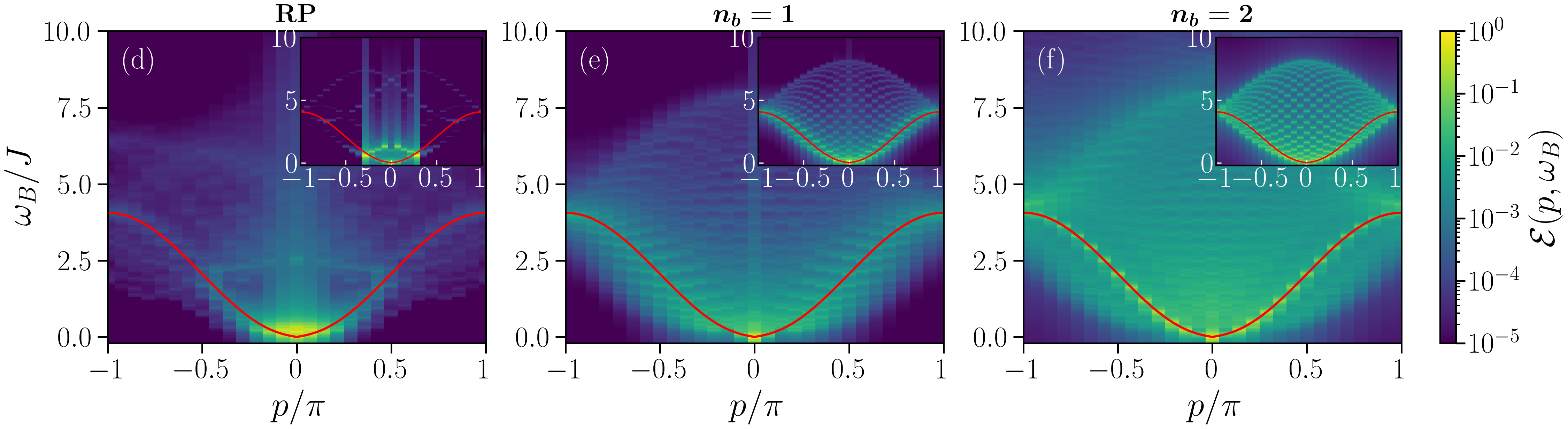}
    \caption{Polaron entanglement spectra for $g/J=-1$ (top row) and $g/J=-5$ (bottom row), with the repulsive-polaron, $n_b=1$, and $n_b=2$ branches shown from left to right. Here we have $U/J=0.25$ with $(L,N)=(28,7)$ and with one impurity, which are the same parameters as in Fig.~\ref{fig:polaron_spec} and Fig.~\ref{fig:polaron_g3}. 
    The main panels show the ED results, while the insets show the Bogoliubov-Chevy results. The red curve is the Bogoliubov dispersion of the bath. The broadening is $\Gamma = 0.05J.$}
    \label{fig:ED_entanglement_polarons}
\end{figure*}

\begin{figure*}
    \centering
    \includegraphics[width=0.75\textwidth]{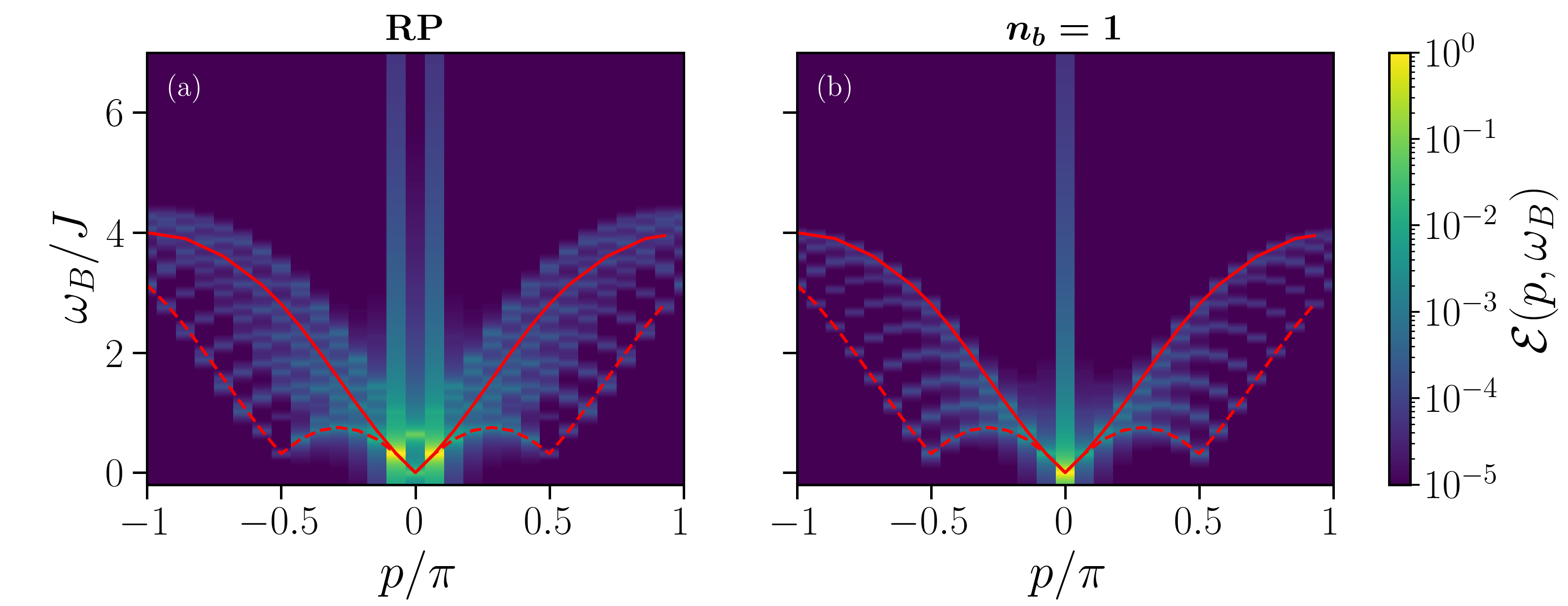}
    \includegraphics[width=0.75\textwidth]{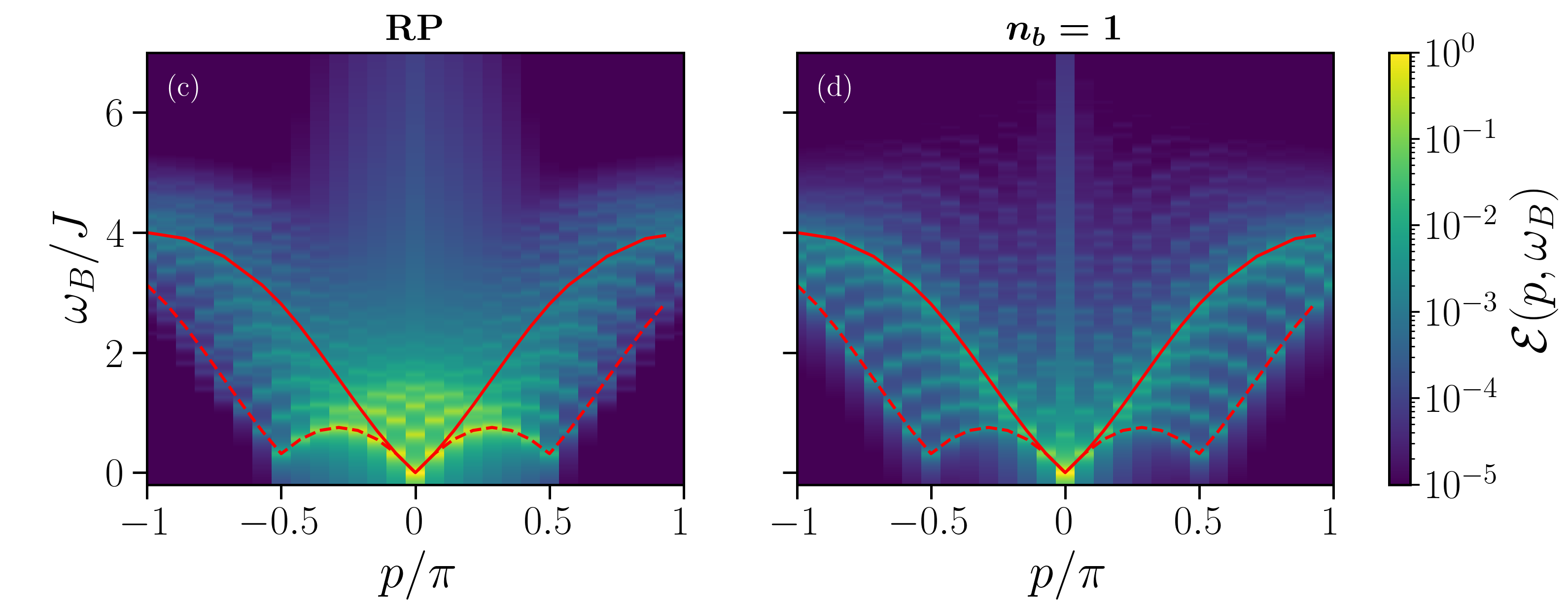}
      \caption{Polaron entanglement spectra from ED in the TG limit ($U/J\to\infty$, hard-core bosons) for $(L,N)=(28,7)$ and one impurity. Rows correspond to $g/J=-1$ (top) and $g/J=-5$ (bottom), with the repulsive polaron (left) and the $n_b=1$ bound-state branch (right). The solid and dashed red curves are the upper and lower boundaries of the particle-hole continuum, respectively.}
    \label{fig:TG_entanglement}
\end{figure*}

As we have laid out in Sec.~\ref{subsec:chevy}, the Chevy ansatz is a variational wavefunction in which the impurity is explicitly dressed with excitations from the bath. Within the Bogoliubov approximation, the latter are the phonons living on top of the condensate. The extent to which this Bogoliubov-Chevy approximation captures the features of the polaron spectral function informs us then whether the phononic modes in the bath are indeed responsible for the polaron dressing, or whether higher-order processes are also relevant. 

Figure~\ref{fig:Chevy_polaron} shows the momentum-resolved polaron spectral function obtained within the Chevy approximation, to be compared with Fig.~\ref{fig:polaron_spec}, where the same density $n=1/4$, boson-boson interaction $U/J=0.25$ and impurity-boson interaction $g/J=-5$ were used. In the left panel, we use the one-phonon version of the Chevy ansatz (i.e., with $\psi_{k_1, k_2}^q=0$), while in the right panel we include up to two phonons, as defined in Eq.~(\ref{eq:chevy}).

The first important observation is that in order to capture the $n_b$-th branch one needs to include at least $n_b$ phonons in the Chevy ansatz. In particular, the second-order Chevy approximation takes into account non-perturbatively the three-body correlations and predicts the $n_b=2$ peak, which is missed in first-order Chevy ansatz. While this may be considered a fundamental limitation, we recall that the low $n_b$ peaks take most of the oscillator strength and the deep lines are rather dark [Fig.~\ref{fig:peaks}], so that in practice the most visible peaks are accounted for by the variational method.

Furthermore, the second-order Chevy ansatz predicts the continuum in between the RP and $n_b=1$ peaks observed in ED. However, this scattering continuum carries more spectral weight and occupies a larger portion of momentum space than in ED. We speculate that this arises because the restricted variational space of the Chevy ansatz underestimates bound-state formation and thus shifts spectral weight toward unbound scattering configurations. The sharp feature at momentum $\pi$, specific to lattice polarons, is  captured by the second-order Chevy approximation, but not at first order. 

Although the second-order Chevy ansatz captures the qualitative features of the polaron spectral function quite well, we nevertheless observe that the quantitative accuracy is limited. In particular, the frequencies of the $n_b=1,2$ lines deviate significantly from the ED result. Moreover, the accuracy of this approximation deteriorates quickly as the bath interaction is increased. Indeed, whereas we have observed in ED [Fig.~\ref{fig:spec_vs_U}] that the spectral lines are strongly dependent on $U$, we find that the BC approximation shows negligible dependence. Since the Bogoliubov approximation assumes non-interacting phonon modes, this failure to capture strong-interaction effects in the bath is expected.

\subsection{Polaron entanglement spectrum}
\label{sec:entanglement}

In this section we will investigate the nature of the different branches in the polaron spectral function by looking at the polaron entanglement spectrum of these polaron states, as explained in Sec.~\ref{subsec:method_ent}. At weak bath-impurity coupling $g/J$, perturbation theory predicts that the polaron is dressed by modes in the bath that are also visible in the DSF (i.e., neutral density fluctuation modes). For increasing couplings, we expect that more and more bath modes will be involved in the polaron dressing. In order to investigate this picture, we analyze the polaron entanglement spectra in two bath regimes: a weakly interacting Bose gas and the Tonks-Girardeau limit. In each case, we compare the dressing at different impurity-boson interaction strengths. We will also compare to the polaron entanglement spectrum that is obtained within the Bogoliubov-Chevy approximation, in order to assess to what extent the qualitative features of the polaron dressing are captured by this approach.

Figure~\ref{fig:ED_entanglement_polarons} shows the polaron entanglement spectra of selected polaron branches in a weakly interacting bath ($U/J=0.25$), for both weak ($g/J=-1$, top row) and strong ($g/J=-5$, bottom row) impurity-boson coupling. The main panels show ED results and the insets show the Bogoliubov-Chevy approximation. We observe that even at relatively weak impurity-boson coupling (top row), the dressing weight extends over a broad range of bath excitation energies away from the Bogoliubov dispersion. The two-body and three-body bound-state branches appear more consistent with the expectation of dressing by modes visible in the DSF. For stronger impurity-boson coupling (bottom row), the dressing weight extends over a wider range of bath excitation energies for the higher-energy polaron branches. Compared with those branches, the $n_b=2$ bound state has more of its weight concentrated near the Bogoliubov dispersion. This comparison reveals the role of bath modes beyond the weak impurity-coupling picture, without assuming that the DSF alone determines the dressing.

\begin{figure}[t]
    \centering
    \includegraphics[width=\linewidth]{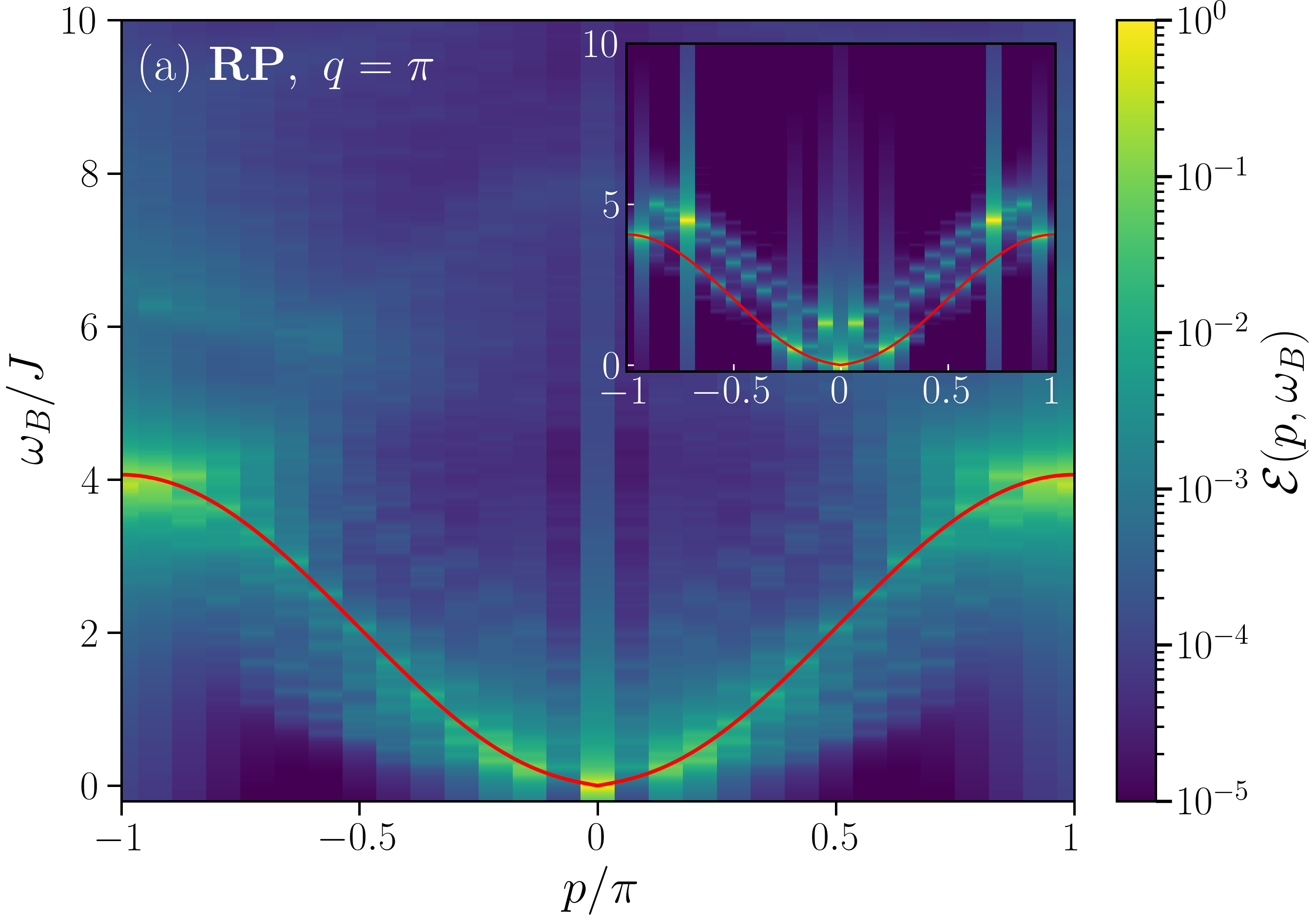}
    \includegraphics[width=\linewidth]{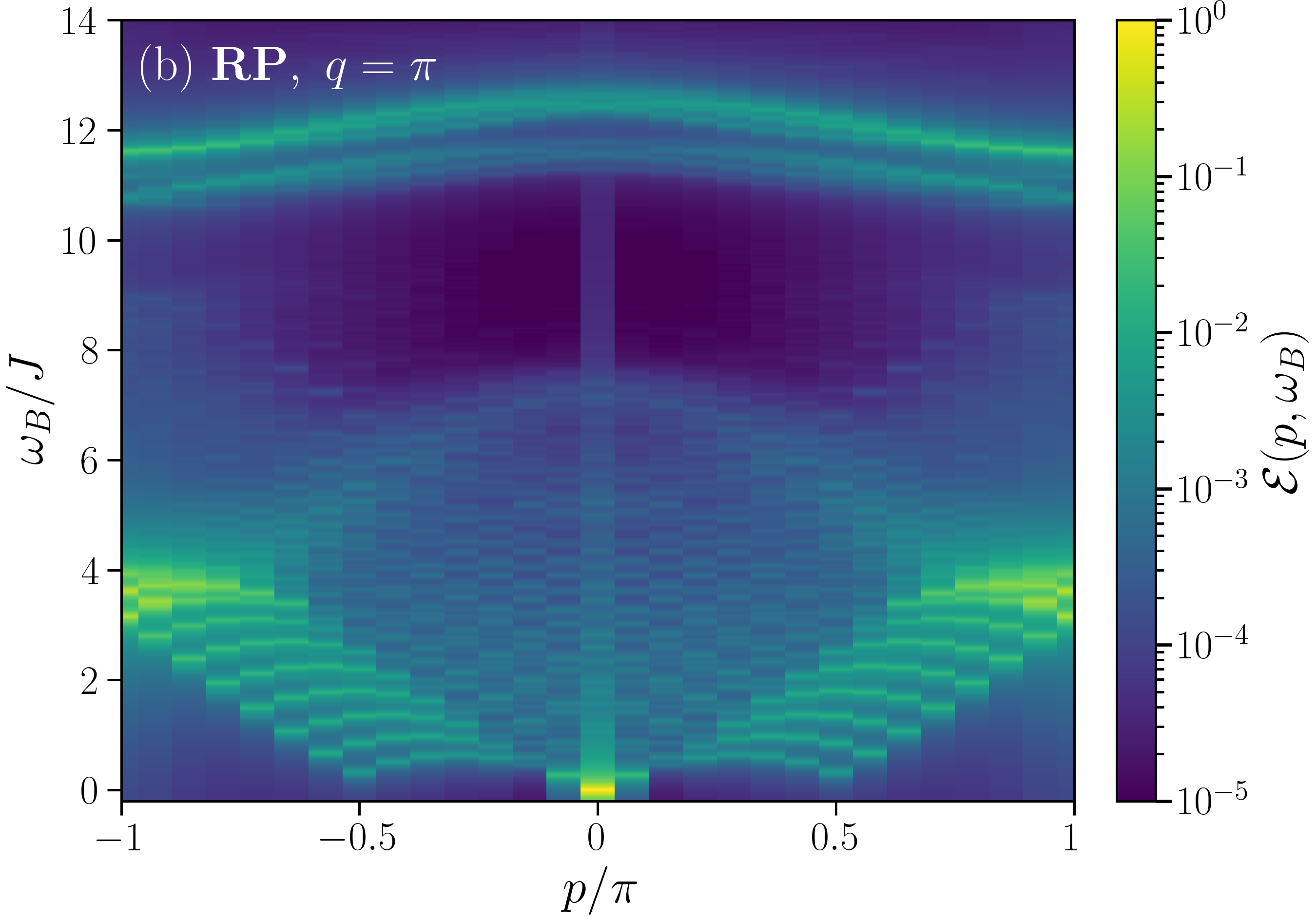}
    \caption{Polaron entanglement spectrum of the repulsive polaron at total momentum $\pi$ for $L=28$, $N=7$, $g=-5J$, and $U=0.25J$ (top) and $U=8J$ (bottom). The main panel shows the ED result, while the inset shows the Bogoliubov-Chevy result when it is relevant (for $U=0.25J$ only). The red curve is the Bogoliubov dispersion of the bath.}
    \label{fig:pi_momentum_repulsive_polaron}
\end{figure}

We next consider the Tonks-Girardeau limit, $U/J\to\infty$. The density sector maps to that of free fermions~\cite{Girardeau1960}, and the type I and type II boundaries delimit the particle-hole continuum. Figure~\ref{fig:TG_entanglement} compares the polaron entanglement spectra of the repulsive polaron and the bound-state branch in this limit. Figure~\ref{fig:TG_entanglement} shows that
the repulsive polaron carries substantial dressing weight near the type I excitation boundary, especially at stronger impurity-boson coupling. Its dressing extends over a wider range of bath momenta and energies than that of the $n_b=1$ bound state. The $n_b=1$ state is also dressed by a broad range of bath excitations, with weight both within and beyond the continuum visible in the DSF.

So far, we have examined the dressing of polaron states at zero total momentum. We now turn to the additional branch that appears near total momentum $q=\pi$ in Fig.~\ref{fig:polaron_spec}. This branch is a lattice effect with no direct counterpart in the continuum. Its polaron entanglement spectrum is shown in Fig.~\ref{fig:pi_momentum_repulsive_polaron}. For $U/J=8$ [panel (b)], the dressing has a prominent contribution at the energies of repulsively bound doublons. This contribution lies beyond the low-energy Luttinger-liquid description and is not explicitly included in the Bogoliubov bath spectrum. In the weakly interacting bath at $U/J=0.25$ [panel (a)], we still find a concentration of weight near the Bogoliubov dispersion.

\section{Extension to ordered baths}
\label{sec:ordered_baths}

In the previous sections, we have established a numerical framework for investigating polaron formation in the superfluid phase of the Bose-Hubbard model. Let us now extend the model to the situation where the bath develops crystalline order, and apply the same framework to investigate the effect of the bath ordering on the polaron spectral function. We will examine two settings. First, we add a dipolar interaction term that leads to a spontaneous breaking of translation symmetry when the density is fixed to a commensurate value. Second, we apply a potential that breaks the translation symmetry explicitly. The comparison between these two situations helps us to identify which new features arise from crystalline order in the bath in the polaron spectral function.

\subsection{Extension to the dipolar Bose gas}
\label{subsec:Spontaneous_symmetry_breaking}

In this section, we consider a bath described by an extended  Bose-Hubbard model with dipolar interactions. We supplement the bath Hamiltonian of Eq.~(\ref{eq:Hamiltonian_bath}) with the long-range interaction term
\begin{align} \label{eq:dipolar}
    \hat{H}_{dip} = \sum_{i<j}V_{ij} \, \hat{n}_i\hat{n}_j \;,
\end{align}
where 
\begin{equation}
V_{ij}=\frac{V_{dd}}{n^3} \; \frac{1}{|i-j|^3} \;.
\end{equation}
In a periodic lattice, the distance between sites $i$ and $j$ is more properly defined as $\min(|i-j|,L-|i-j|)$, although this distinction becomes irrelevant in the thermodynamic limit. Note that, given the divergence of the dipolar potential at zero distance, we require the bosons to have a  hard core. The coupling strength is scaled by the density, which in the strongly interacting regime determines the crystal spacing, so that the relevant energy scale is given by $V_{dd}$.

\begin{figure}
    \centering
    \includegraphics[width = \linewidth]{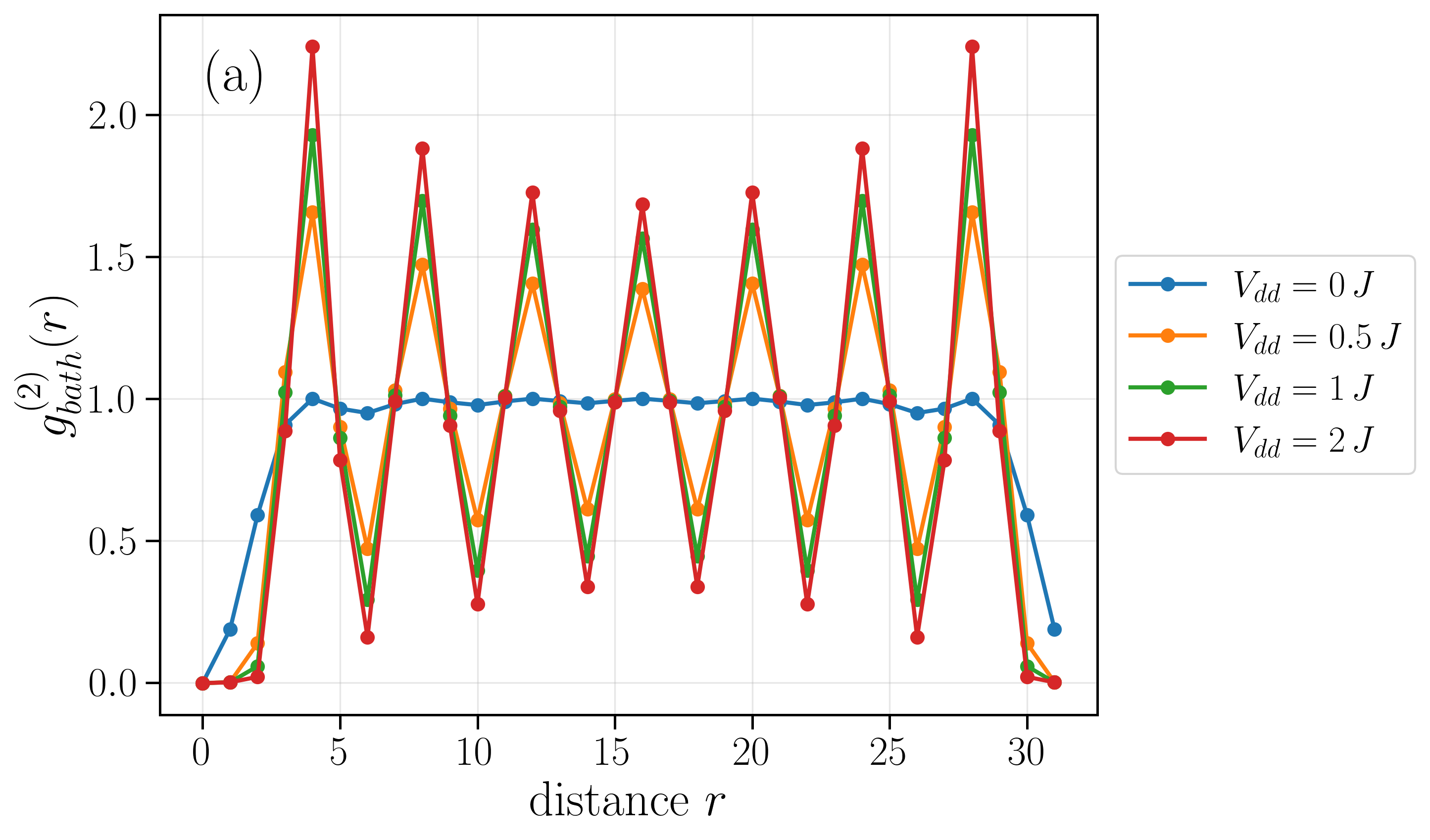}
    \includegraphics[width = \linewidth]{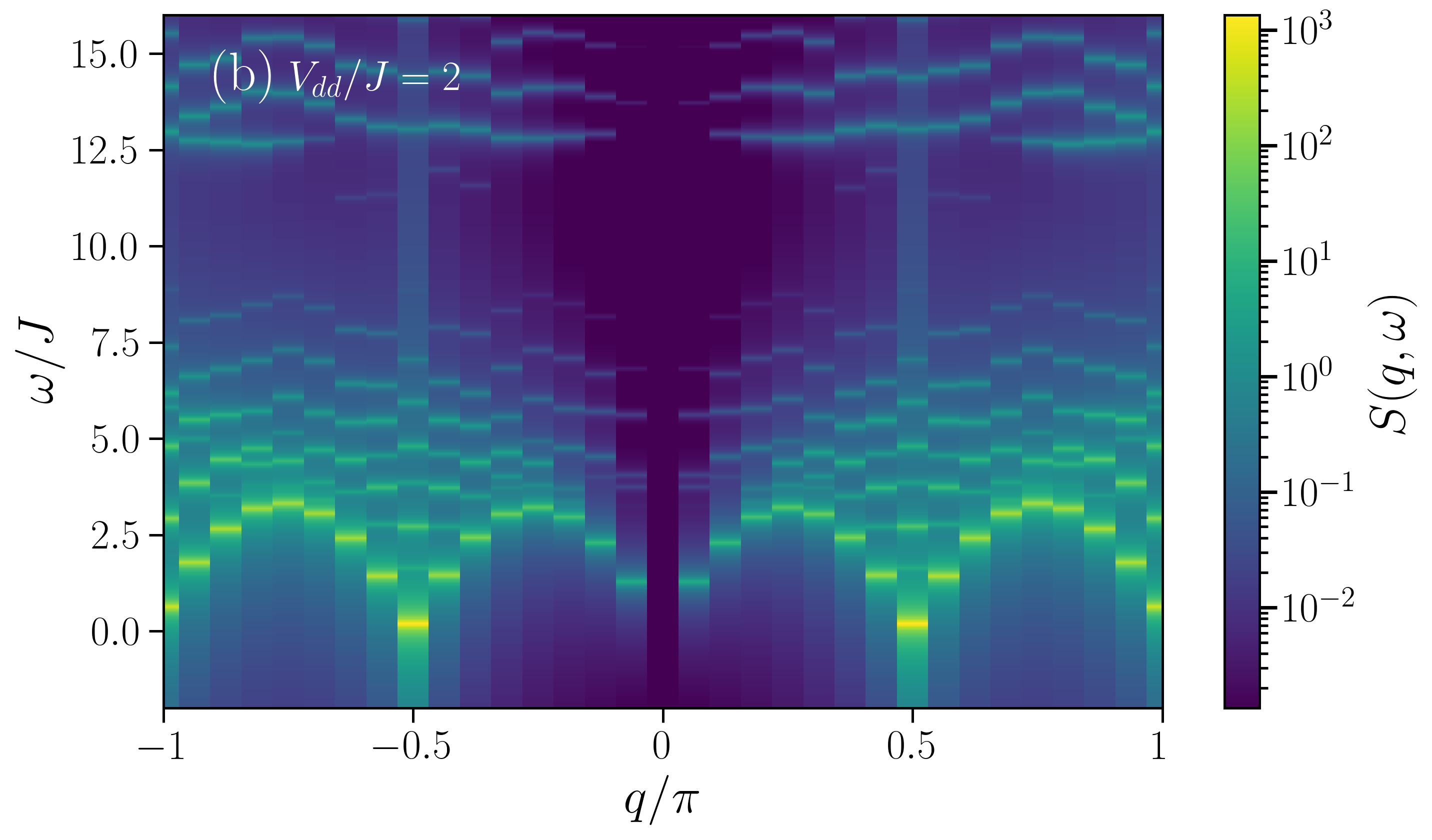}
    \caption{(a) Bath density correlation of the bosonic Wigner crystal for different $V_{dd}$ values. (b)
    DSF of the dipolar hard-core Bose gas at $V_{dd} /J = 2$, for $L = 32$ and $N = 8$.}
    \label{fig:DSF_Wigner}
\end{figure}

When the dipolar interaction is increased, the system develops strong crystalline correlations. Since performing ED on finite size lattices does not allow for spontaneous symmetry breaking, the emergence of the crystal is monitored by looking at the density-density correlations. In Fig.~\ref{fig:DSF_Wigner} (a) we display 
\begin{equation}
   g^{(2)}_{\rm bath}(r) = \frac{1}{n^2L} \sum_x \langle \hat{n}_{x+r} \hat{n}_{x} \rangle - \frac{\delta_{r,0}}{n},
\end{equation}
for a system of $L=32$ sites at density $n=1/4$, in the absence of the impurity. When $V_{dd}$ is small, we recover the density correlations of the non-interacting Fermi gas, typical of hard core bosons (blue curve), occurring at a wavelength $2\pi/q$ with momentum $q=2k_F=2\pi n$. For larger $V_{dd}$, these oscillations develop into sharp peaks occurring every four sites (since $n=1/4$). Already for $V_{dd}/J=2$, the peaks decay slowly in $r$. Panel (b) shows the DSF of the dipolar gas at $V_{dd}/J=2$, where we observe a low-lying dispersion of the form $\sim|\sin(2q)|$, reminiscent of the dispersion of a chain of coupled harmonic oscillators. Indeed, the energetically favorable configuration consists of one particle every four sites. Since the dipolar potential is convex, expanding the interaction energy around this configuration to second order yields an effective chain of coupled harmonic oscillators.

\begin{figure}[t]
    \centering
    \includegraphics[width=\linewidth]{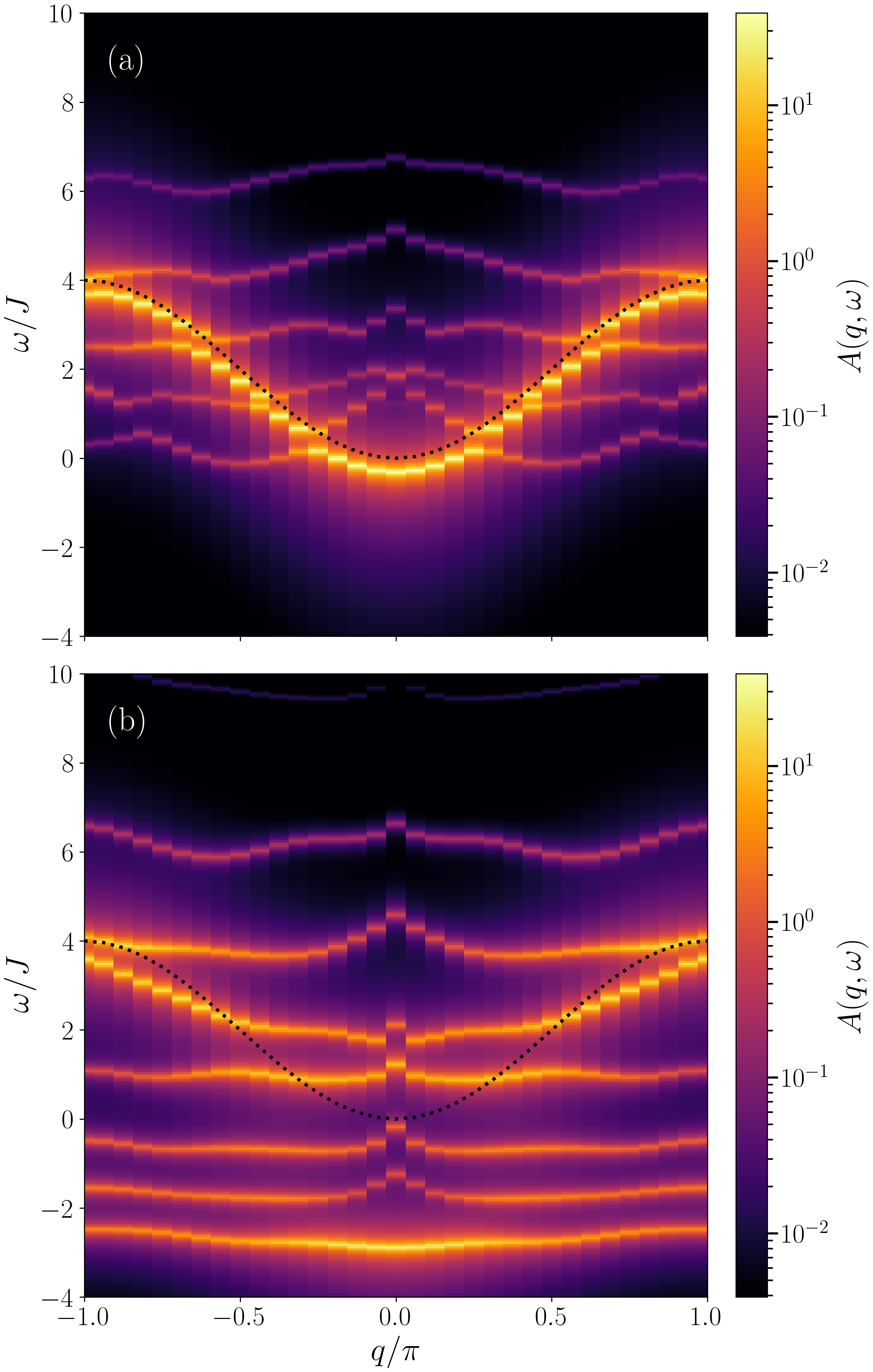}
    \caption{Polaron spectral function $A(q,\omega)$ in a bath with dipolar interactions $V_{dd}/J=2$ at quarter filling $n=1/4$ computed with ED with $(L,N)=(32,8)$; the impurity-bath coupling is $g/J=-1$ (a) and $g/J=-5$ (b). The black dotted line is the free impurity spectrum.}
    \label{fig:Wigner_polaron_spec}
\end{figure}

Fig.~\ref{fig:Wigner_polaron_spec} shows the momentum-resolved polaron spectral function $A(q,\omega)$ for a bath with filling $n=1/4$ and $V_{dd}/J=2$, with impurity-bath coupling $g/J=-1$ (Fig.~\ref{fig:Wigner_polaron_spec}(a)) and $g/J=-5$ (Fig.~\ref{fig:Wigner_polaron_spec}(b)). We first observe that the crystal ordering leads to a folding of the impurity spectrum, in this case at the crystal momentum $q=2\pi n=\pi/2$ deduced from the density. This is more visible in the regime of weak bath-impurity coupling, which can be treated perturbatively. Secondly, the strong correlations in the crystal enhance the effective mass of the bosons, which leads to a significant flattening of the attractive polaron lines. 

\begin{figure}[t]
    \centering
     \includegraphics[width = \linewidth]{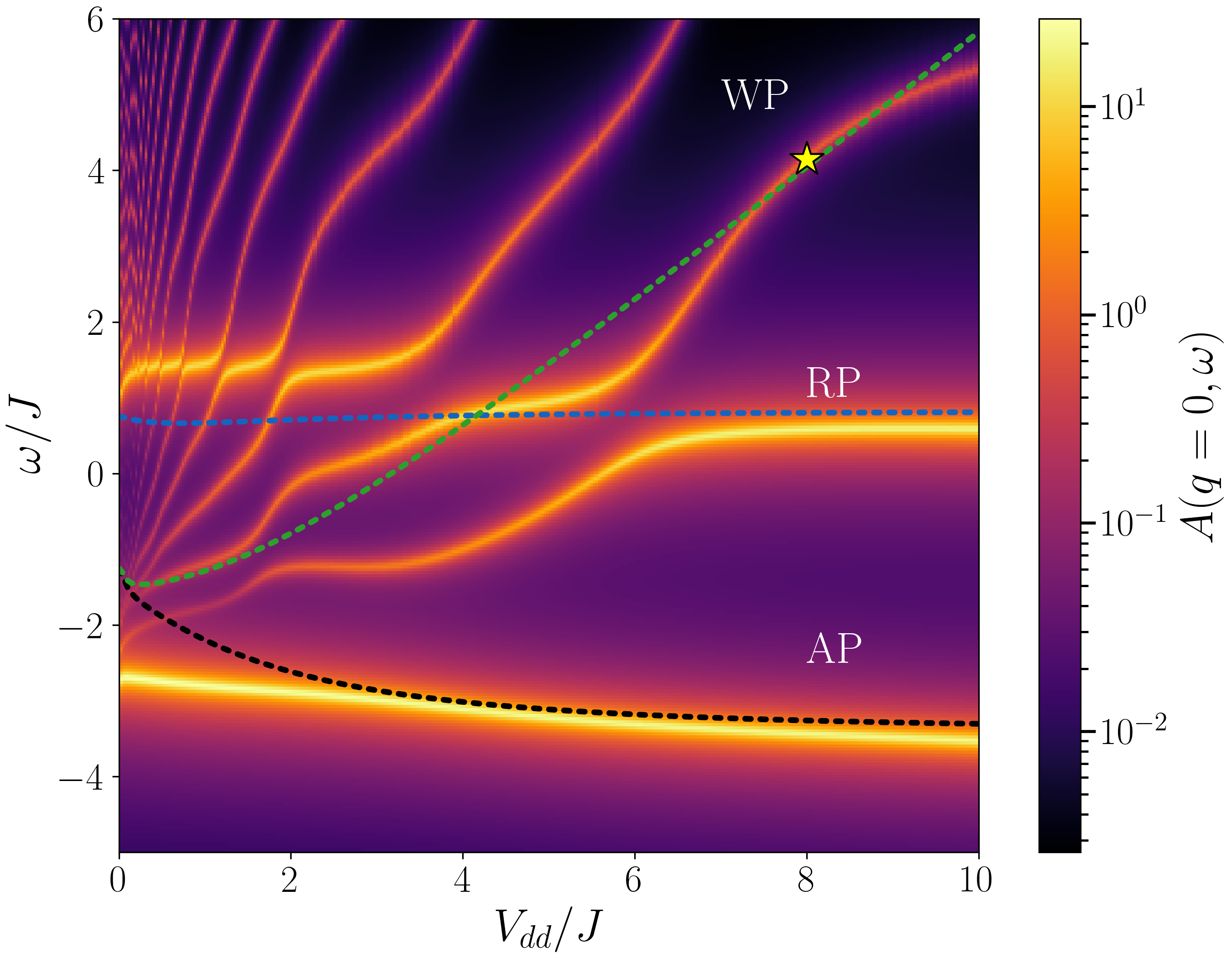}
     \caption{Polaron spectral function at zero momentum $A(q=0,\omega)$ for a dipolar Bose-Hubbard model at $g/J=-5$ with $(L,N)=(32,8)$. The black and blue dotted lines are estimates for the attractive and repulsive polaron energies, respectively, whereas the green dotted line corresponds to our estimate of the Wigner polaron energy.     The yellow star indicates the location of the WP branch for $V_{dd}/J=8$ and is analyzed in Fig.~\ref{fig:Wigner_ent}.}
     \label{fig:Wigner_polaron}
\end{figure}

In order to interpret the nature of the different branches in this polaron spectral function, it is instructive to study their behavior as a function of $V_{dd}$. Figure~\ref{fig:Wigner_polaron} shows the polaron spectral function $A(q,\omega)$ at total momentum $q=0$ as a function of the dipolar interaction strength $V_{dd}$.

We obtain an estimate of the two lowest-lying branches by applying a mean-field decoupling of the bath-impurity interactions, i.e., we consider an impurity moving in a static external potential given by the bath ground-state density profile. For the latter, we solve a self-consistent Hartree-Fock approximation for the bath Hamiltonian [Eq.~\eqref{eq:dipolar}, yielding a profile $\rho_b(j)$. In this mean-field picture, the effective quadratic Hamiltonian for the impurity is thus given by
\begin{align}
    \hat H_{i,\mathrm{mf}} =\hat H_i +g\sum_{j}\rho_b(j)\hat c_j^\dagger \hat{c}_j.
\end{align}
The two lowest-lying solutions of this mean-field Hamiltonian at zero momentum correspond to the attractive (AP) and repulsive polaron (RP) lines, and are shown on Fig.~\ref{fig:Wigner_polaron}. We observe that these qualitative estimates follow the two lowest-lying branches in the spectral function quite closely. 

We observe a third branch that starts at energies close to the attractive polaron and blueshifts with $V_{dd}$. When it crosses the repulsive polaron energy, it gives rise to a strong avoided crossing. We interpret this state in analogy with Wigner polaron (WP) physics previously identified in fermionic systems~\cite{Amelio2024ed, Amelio2024insulators, Adlong2026}: a bound boson-impurity state dressed by one excitation of the crystal. We find a qualitative estimate of this WP line as follows. 
The classical energy cost of displacing the dipolar particles from their equilibrium positions is denoted by 
\begin{align}
    \Delta E_{\mathrm{classical}}= \frac{V_{dd}}{n^3}\sum_{i<j}\left[ \frac{1}{|x_j -x_i|^3} -\frac{1}{|x_j^{(0)} -x_i^{(0)}|^3} \right],
\end{align}
where $x_i^{(0)}$ and $x_i$ denote the equilibrium and displaced bath particle positions, respectively. In our approximation, only one bath particle is displaced by one lattice sites, so we set $x_i^{(0)}=4i$ and $x_i=x_i^{(0)}+\delta_{i,0}$. The energy of such a phonon-like excitation scales with $V_{dd}$, and we have plotted the corresponding line in Fig.~\ref{fig:Wigner_polaron}. This estimate of the WP branch seems to capture the observed branch in the spectral function quite well.

\begin{figure}[t]
    \centering
     \includegraphics[width = \linewidth]{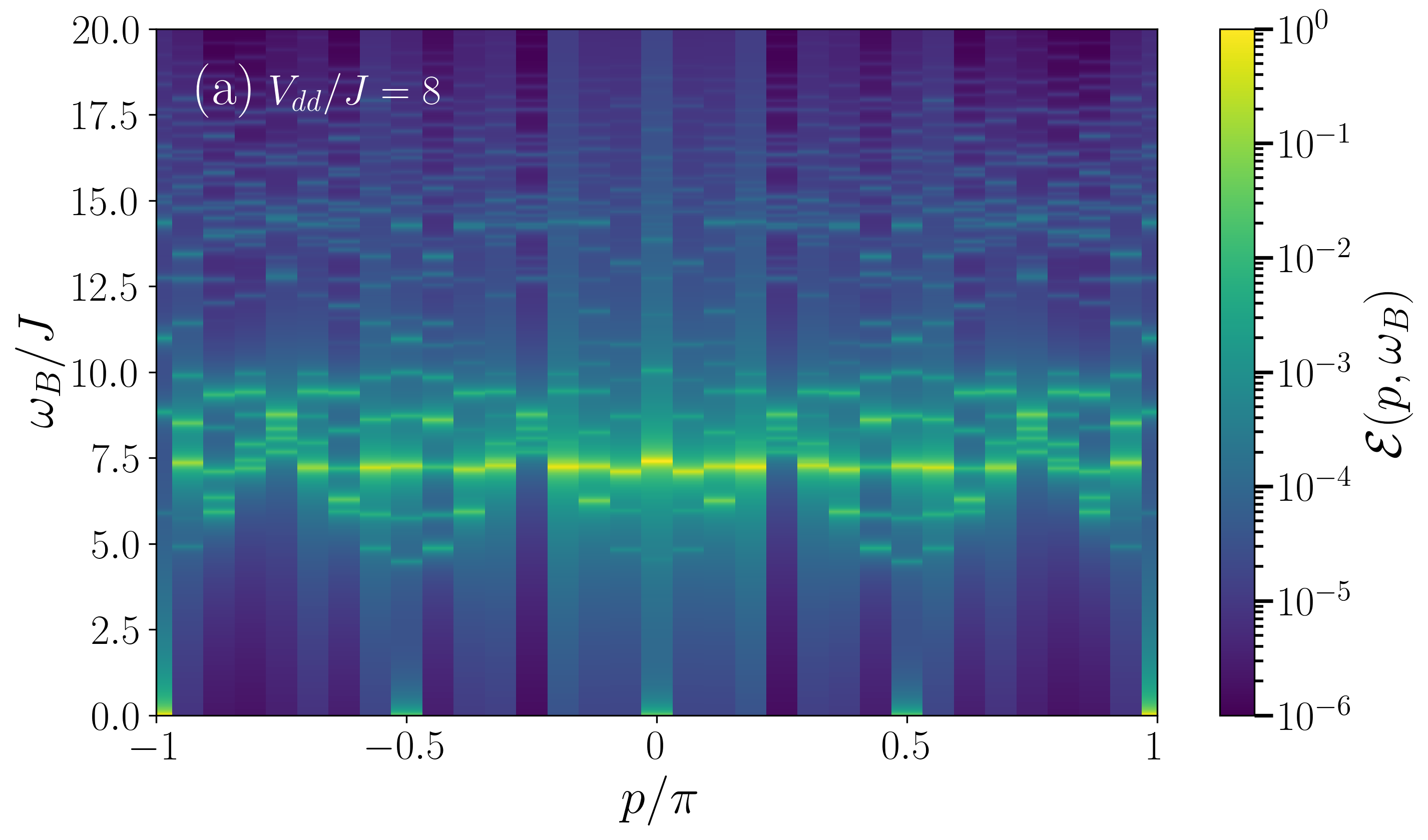}
     \includegraphics[width = \linewidth]{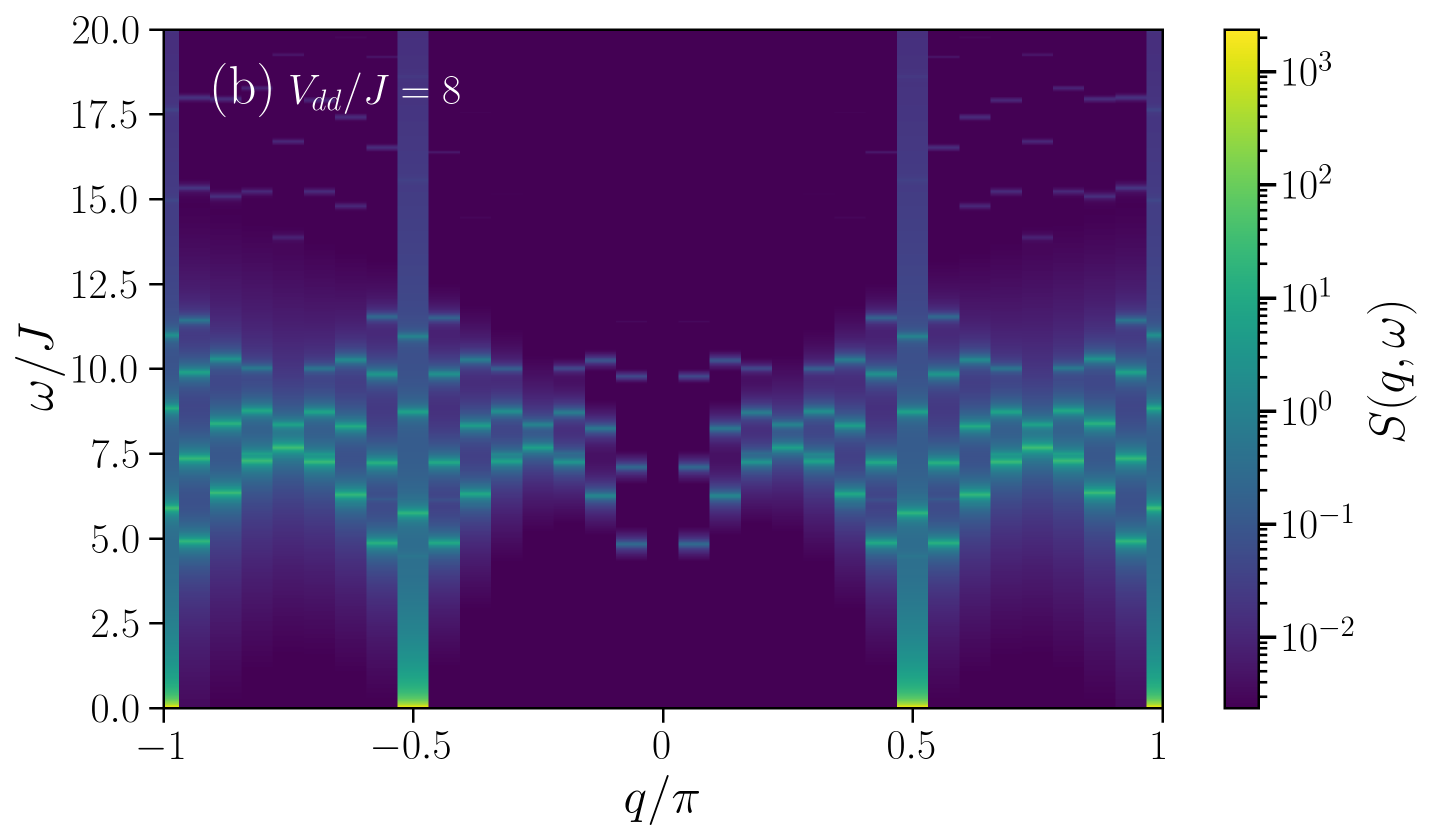}
     \caption{(a) The polaron entanglement spectrum $\mathcal{E}(p,\omega_B)$ of the Wigner polaron state indicated with the star in Fig.~\ref{fig:Wigner_polaron}; (b) The DSF $S(q,\omega)$ of the dipolar gas. Both panels correspond to $V_{dd}/J=8$ and $(L,N)=(32,8)$, with impurity-bath coupling $g/J=-5$.
     }
    \label{fig:Wigner_ent}
\end{figure}

In order to confirm this interpretation, in Fig.~\ref{fig:Wigner_ent}(a) we show the polaron entanglement spectrum of the WP state marked by the yellow star in Fig.~\ref{fig:Wigner_polaron}, and compare it to the bath DSF in Fig.~\ref{fig:Wigner_ent}(b), both at $V_{dd}/J=8$. Interestingly, the modes that contribute the most to the dressing of the Wigner polaron have energies close to the classical defect energy (i.e., the energy cost of locally disturbing the Wigner crystal). Moreover, the nearly flat dispersion of these modes is consistent with the picture of a local defect, rather than the dressing of highly dispersive phonon modes.
 
\subsection{Tonks-Girardeau polaron in a periodic potential}
\label{subsec:TG_periodic}

To understand the features of the dipolar spectrum, we consider a simpler model in which the bath periodicity is imposed externally. We apply a sinusoidal potential to the bath only,
\begin{equation}
    \hat H_{ext}
    = V_{ext}\sum_x \cos(q_{ext}x)\hat n_x,
    \qquad q_{ext}=\frac{\pi}{2}.
\end{equation}
Here $V_{ext}$ is the amplitude of the modulation, and $q_{ext}=\pi/2$ gives a period of four lattice sites, matching the periodicity of the density correlations in the dipolar gas at quarter filling. In the Tonks-Girardeau limit, we can vary the strength of the imposed modulation and follow how the polaron spectrum responds. The corresponding results for a weakly interacting Bose gas are given in Appendix~\ref{app:sine}.

\begin{figure}[t]
    \centering
    \includegraphics[width = \linewidth]{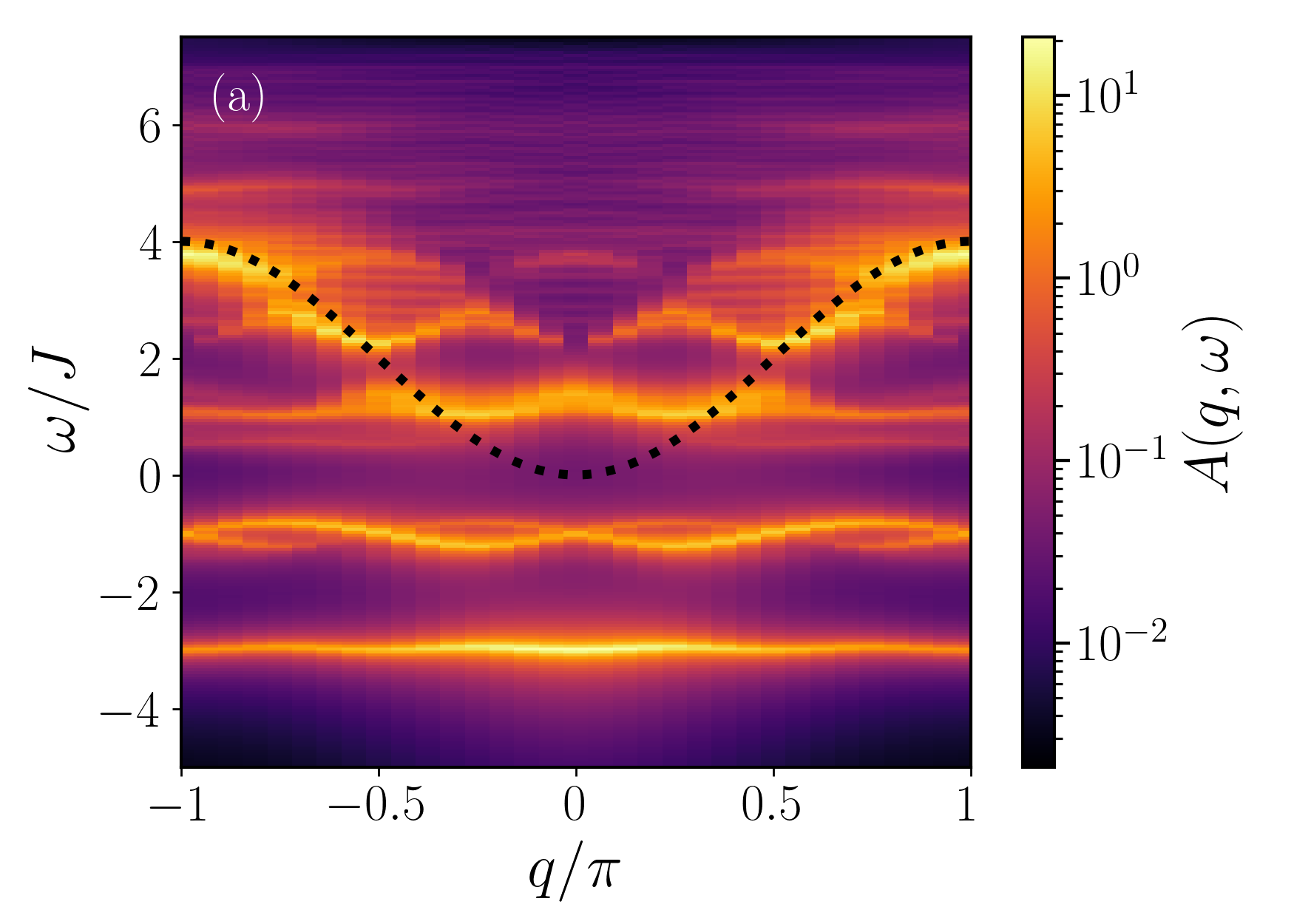}
    \includegraphics[width = \linewidth]{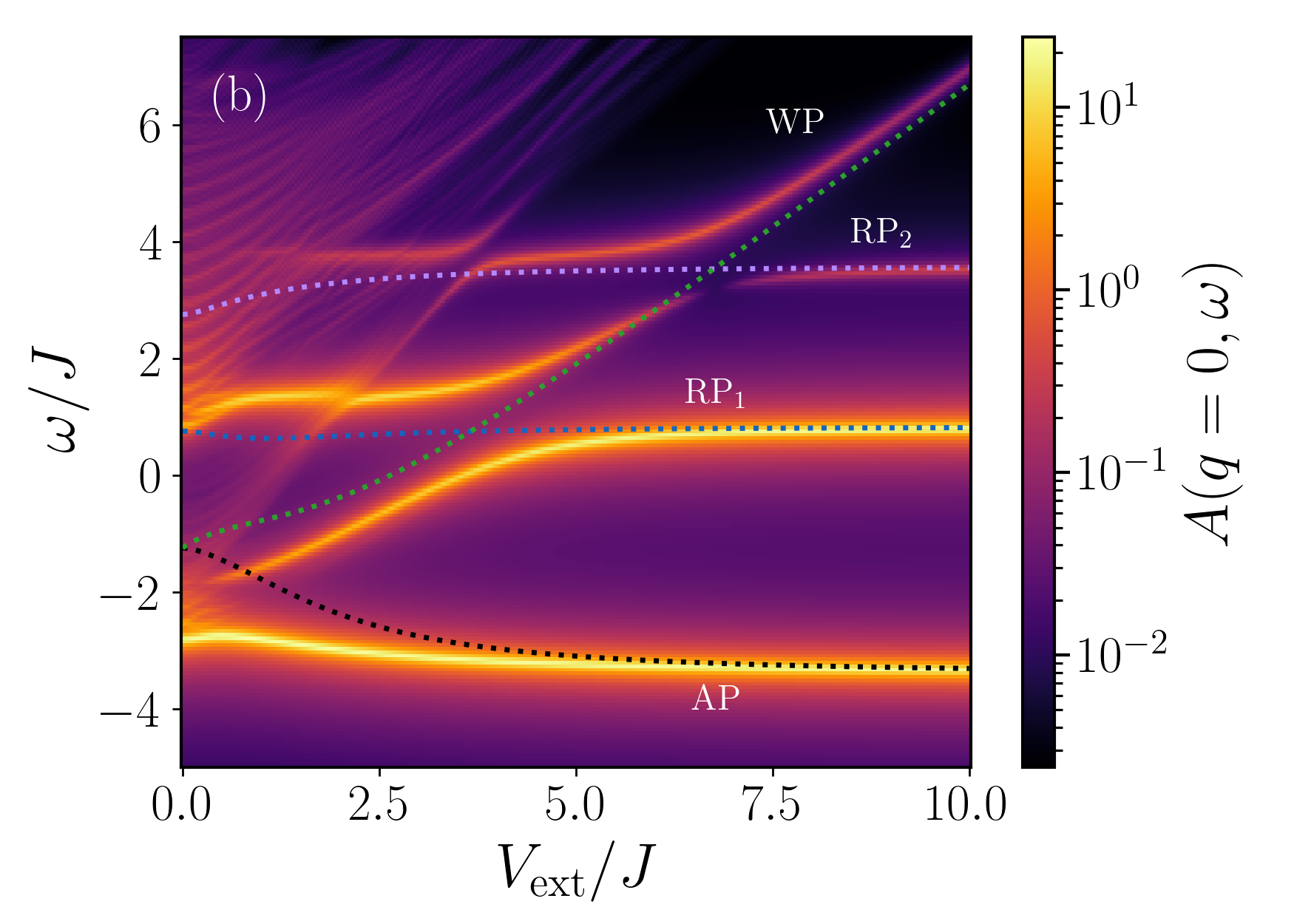}
    \caption{Polaron spectral function for a TG bath in a four-site periodic potential. In panel (a) we plot the full momentum-resolved spectral function $A(q,\omega)$ at $V_{ext}/J=2$, whereas in panel (b) we plot the zero-momentum slice $A(q=0,\omega)$ as a function of $V_{ext}$. For both panels we set $g/J=-5$ with $(L,N)=(32,8)$. The dotted lines are obtained by considering an impurity moving in a static potential provided by the bath density, i.e., $V(x)= g\rho_b(x)$.}
    \label{fig:TG_sine_ED}
\end{figure}

In Fig.~\ref{fig:TG_sine_ED}(a) we show the polaron spectral function $A(q,\omega)$, where we observe the folded branches and avoided crossings. In Fig.~\ref{fig:TG_sine_ED}(b) we plot $A(q=0,\omega)$ as a function of the external potential. To interpret the repulsive branches in this figure, we consider an impurity moving in the static potential $g \rho_b(x)$ generated by the modulated bath density. The four-site unit cell gives four impurity states at zero reduced momentum. One is odd under inversion about a potential minimum and has zero overlap with the even, uniform impurity state created by injection at $q=0$. The three remaining states can contribute to the spectrum, giving the main repulsive branch and two visible umklapp replicas ($RP_1$ and $RP_2$).

Panel (b) also shows an additional branch that closely follows the energy obtained by adding a bath excitation to the attractive-polaron branch. This agreement supports the same dressing picture used to interpret the Wigner-polaron-like branch in the dipolar gas. The imposed potential gives a direct way to test this picture experimentally. One can vary $V_{ext}$ and use zero-momentum impurity injection spectroscopy to track the folded repulsive branches and the additional branch.

\section{Conclusions}
\label{sec:conclusion}

In this work we have provided an extensive study of the polaron spectral function $A(q,\omega)$ of a one-dimensional Bose-Hubbard model in the superfluid phase. We have revealed a particularly rich spectrum with a repulsive polaron branch and a series of attractive polaron branches (i.e., bound states of the impurity with an increasing number of bath particles). We have investigated the behaviour of these different branches on the boson-boson interaction strength in the bath as well as the bath-impurity coupling. 

We have introduced different diagnostics to fully characterize the different branches in the polaron spectral functions. First of all, we looked at the correlation functions in the polaron states, which confirmed the interpretation in terms of repulsive or attractive polaron states. Second, we plotted the polaron entanglement spectrum, which proved a particularly insightful probe to characterize the dressing of the polaron with the bath modes. Finally, we assessed the accuracy of the Bogoliubov-Chevy approach.

We have next applied this framework to the situation where the bath develops charge density wave ordering due to a dipolar interaction term. We have observed that the polaron spectrum folds and that the attractive branch becomes flatter. By increasing the dipolar interaction strength, we see an additional polaron branch rising in energy and undergoing an avoided crossing with the repulsive polaron. Its energy follows the sum of the attractive-polaron energy and a bath excitation energy, supporting its interpretation as a Wigner-polaron-like state.

We believe that this methodological framework can be applied generally to investigate polaron formation in the regimes of strong quantum correlations where approximate methods are often uncontrolled. In particular, our diagnostics can reveal the dressing of the polaron. One application would be to study polaron formation in bosonic lattice gases in the Mott-insulating regime \cite{Colussi2023, Hartweg2025, Alhyder2025, Alhyder2026, Cufar2026}, where the bath excitation spectrum is entirely different from the superfluid modes that we have studied in this work. Tackling these questions for higher-dimensional systems, exact diagonalization will be too limited in system size. We expect that tensor network methods, which have proven powerful for studying polaron formation in two-dimensional topological systems \cite{Vashisht2025}, can be extended to provide access to polaron entanglement spectra to a wide class of settings.

\section*{Acknowledgments}

The authors would like to thank Fabian Grusdt for interesting discussions. We have used AI assistance (Claude, Anthropic) in debugging the numerical codes and proofreading the manuscript. I.A. is supported by Research Foundation Flanders (FWO) [Postdoctoral Fellowship Senior 1231727N]. S.Y.K. is supported by the Fonds de la Recherche Scientifique (FNRS) [Research Fellowship FC67533]. This work was further supported by the ERC (LATIS project) and the Fondation ULB.

\section*{Data availability}

The data that support the findings of this article and the codes to produce them are openly available at~\cite{SYK2026dataandcode}.

\bibliography{bibliography.bib}

\clearpage
\appendix

\section{Polaron entanglement spectrum  from perturbation theory}
\label{app:perturbation}

In this  Appendix, we link the polaron entanglement spectrum to the dynamic structure factor of the bath
using second-order perturbation theory in the small $g$ limit. The impurity-boson interaction in momentum space is
\begin{equation}
    \hat{H}_{bi} = gn+\frac{g}{L}\sum_{k,p} \delta\hat{\rho}_p\hat{c}_{k-p}^\dagger\hat{c}_k,
\end{equation}
where we  used  $\hat{\rho}_p=\delta\hat{\rho}_p+N\delta_{p,0}$ to isolate the zero-momentum component of the interaction. The Bose gas state can be expanded in the basis of its many-body spectrum, according to $\sum_{p,m} \lambda_{p,m} |p,m\rangle_b$, where $p$ is the total momentum of the bosons. The exact Schr\"odinger equation in the total momentum sector $q$ for eigenenergy $\omega$ reads
\begin{multline}
    (\omega-gn-\omega_{p,m}-e_{q-p})\lambda_{p,m} \\
    = \frac{g}{L}\sum_{p',m'}\lambda_{p',m'} {}_b\bra{p,m}\delta\hat{\rho}_{p-p'}\ket{p',m'}_b.
\end{multline}
Let us consider the dressing of an impurity of momentum $q$. At first order in perturbation theory, only an energy  shift  of $gn$  occurs. At second order perturbation theory, the impurity is scattered into an intermediate virtual state of momentum $q-p$. For small $g$, the impurity is close to the bare impurity and at second-order perturbation theory we can use the approximation
$\omega \simeq e_q + g n$ and $\lambda_{0,0} \simeq 1$ to write
\begin{equation}
    \lambda_{p,m} \simeq \frac{g}{L}
    \frac{{}_b\bra{p,m}
    \delta\hat{\rho}_p\ket{\Psi_0}_b}
    {e_{q}-e_{q-p}-\omega_{p,m}}.
\end{equation}
The polaron entanglement spectrum is defined as
$\mathcal{E}(p,\omega_B) = 2\pi \sum_{m}
|\lambda_{p,m}|^2 \delta(\omega_B - \omega_{p,m})$
and at second-order perturbation theory is thus given by
\begin{equation}
    \mathcal{E}(p,\omega_B) =
     \frac{g^2}{L^2}  \frac{S(p,\omega_B)}{(e_{q}-e_{q-p}-\omega_B)^2}.
\end{equation}
This expression provides a direct link between the polaron entanglement spectrum and the 
dynamic structure factor 
\begin{equation}
    S(p,\omega_B) = 2\pi \sum_{m} |{}_b\bra{p,m} \delta\hat{\rho}_p\ket{\Psi_0}_b|^2 \delta(\omega_B - \omega_{p,m})
\end{equation}
of the bath at small impurity-boson coupling $g$.

Note that, strictly speaking, this perturbative derivation  breaks down in the limit of an infinite system, where the spectrum of both the Bose gas and the impurity become gapless. In that case, the residue $\lambda_{0,0}$ vanishes for any small $g$, as a consequence of the quasi-particle breaking~\cite{Schmidt2018}. However, for a finite system, this approach is rigorous and gives a simple qualitative understanding of the link between polaron dressing and the dynamic structure factor of the bath.

\section{Normalized Lanczos recursion}
\label{app:normalized_lanczos}

We give the details of the algorithm that we have used to generate an orthonormal basis (i.e., Lanczos vectors) in which the Hamiltonian $\hat H$ has its symmetric tridiagonal form. To avoid the accumulated norm growth of the unnormalized vectors, we rewrite the recursion directly in terms of normalized vectors. We start from~\cite{Senechal2010}
\begin{equation}
    \ket{u_{n+1}}=(\hH-a_n)\ket{u_n}-b_n^2\ket{u_{n-1}},
\end{equation}
with $\ket{u_{-1}}=0$, $b_0=0$, and a nonzero initial vector $\ket{u_0}$. Define
\begin{align}
    & s_n=\|u_n\|, \\
    & \ket{q_n}=\frac{\ket{u_n}}{s_n}, \\
    & b_n=\frac{s_n}{s_{n-1}}\quad(n\geq1).
\end{align}
The diagonal coefficients are unchanged by normalization,
\begin{equation}
    a_n=\frac{\bra{u_n}\hH\ket{u_n}}{\langle u_n|u_n\rangle}
       =\bra{q_n}\hH\ket{q_n}.
\end{equation}
Dividing the recurrence by $s_n$ and using $s_{n+1}/s_n=b_{n+1}$ gives
\begin{equation} \label{eq:normalized_lanczos_recursion}
    b_{n+1}\ket{q_{n+1}}=(\hH-a_n)\ket{q_n}-b_n\ket{q_{n-1}}.
\end{equation}
Since $\ket{q_{n+1}}$ is normalized, $b_{n+1}$ is simply the norm of the right-hand side of Eq.~\eqref{eq:normalized_lanczos_recursion}, while $a_n$ is obtained as usual from $\bra{q_n}\hH\ket{q_n}$.

\section{Finite-size dependence of the bath-interaction scan}
\label{app:spec_vs_U_finite_size}

\begin{figure*}
    \centering
    \includegraphics[width=0.95\textwidth]{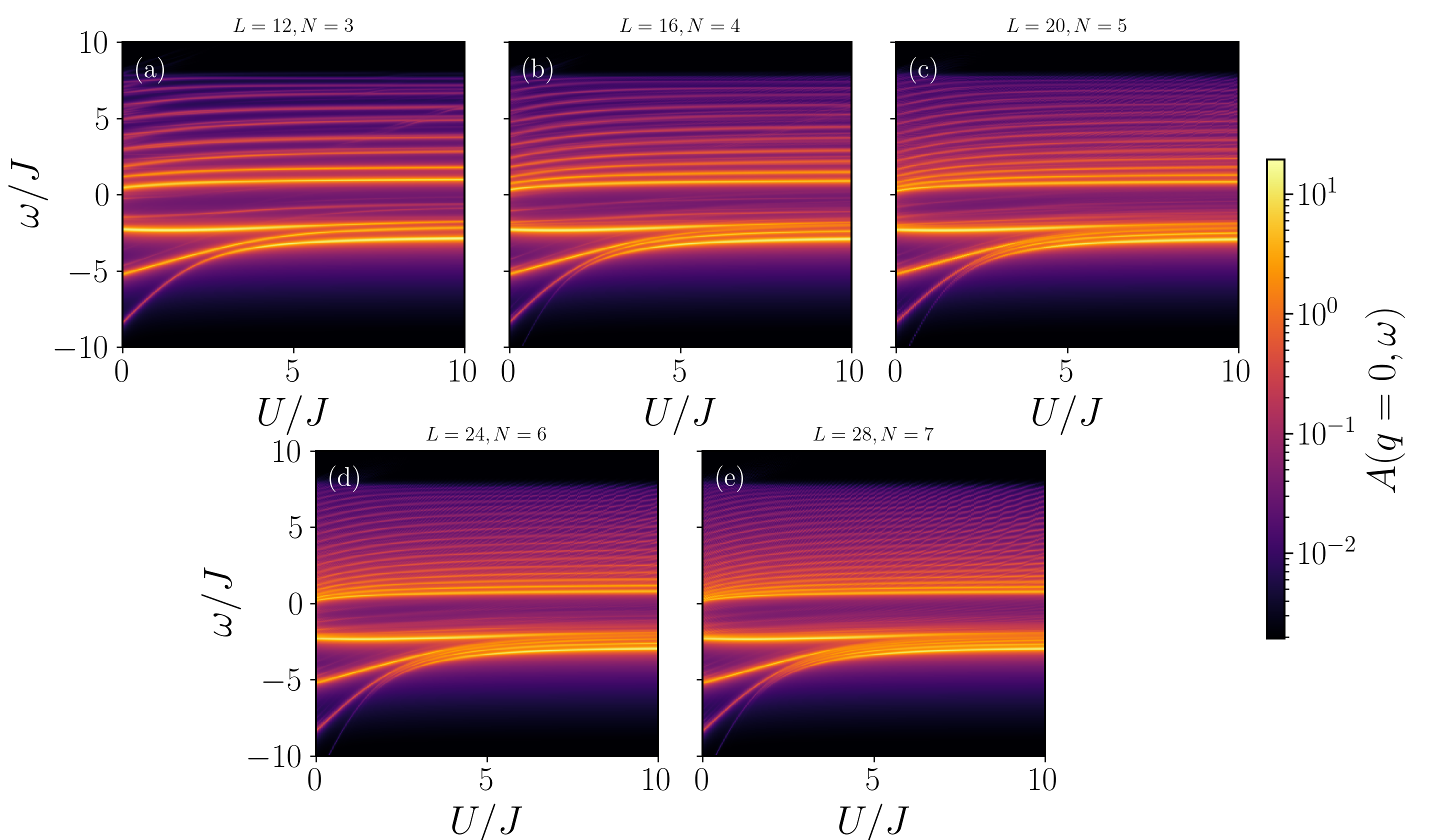}
    \caption{Finite-size comparison of the zero-momentum polaron spectral function versus the bath interaction $U$ for $(L,N)=(12,3)$, $(16,4)$, $(20,5)$, $ (24,6)$, and $(28,7)$. All panels use $n=1/4$, $g=-5J$, Lorentzian broadening $\Gamma=0.05J$ and 300 Lanczos steps.}
    \label{fig:spec_vs_U_finite_size}
\end{figure*}

Fig.~\ref{fig:spec_vs_U_finite_size} compares the zero-momentum spectral function as the bath interaction is varied at fixed density $n=1/4$. Increasing the system size adds progressively more excited-state branches, especially at positive frequency. In contrast, the dominant attractive branch and the principal low-energy spectral features follow the same evolution with $U$ across the five sizes. This comparison shows which features of Fig.~\ref{fig:spec_vs_U} are robust against the finite-size discretization and which features belong to the increasingly dense many-body continuum.

\section{Finite-size dependence of the Wigner-polaron spectrum}
\label{app:wigner_finite_size}

\begin{figure*}
    \centering
    \includegraphics[width=0.95\textwidth]{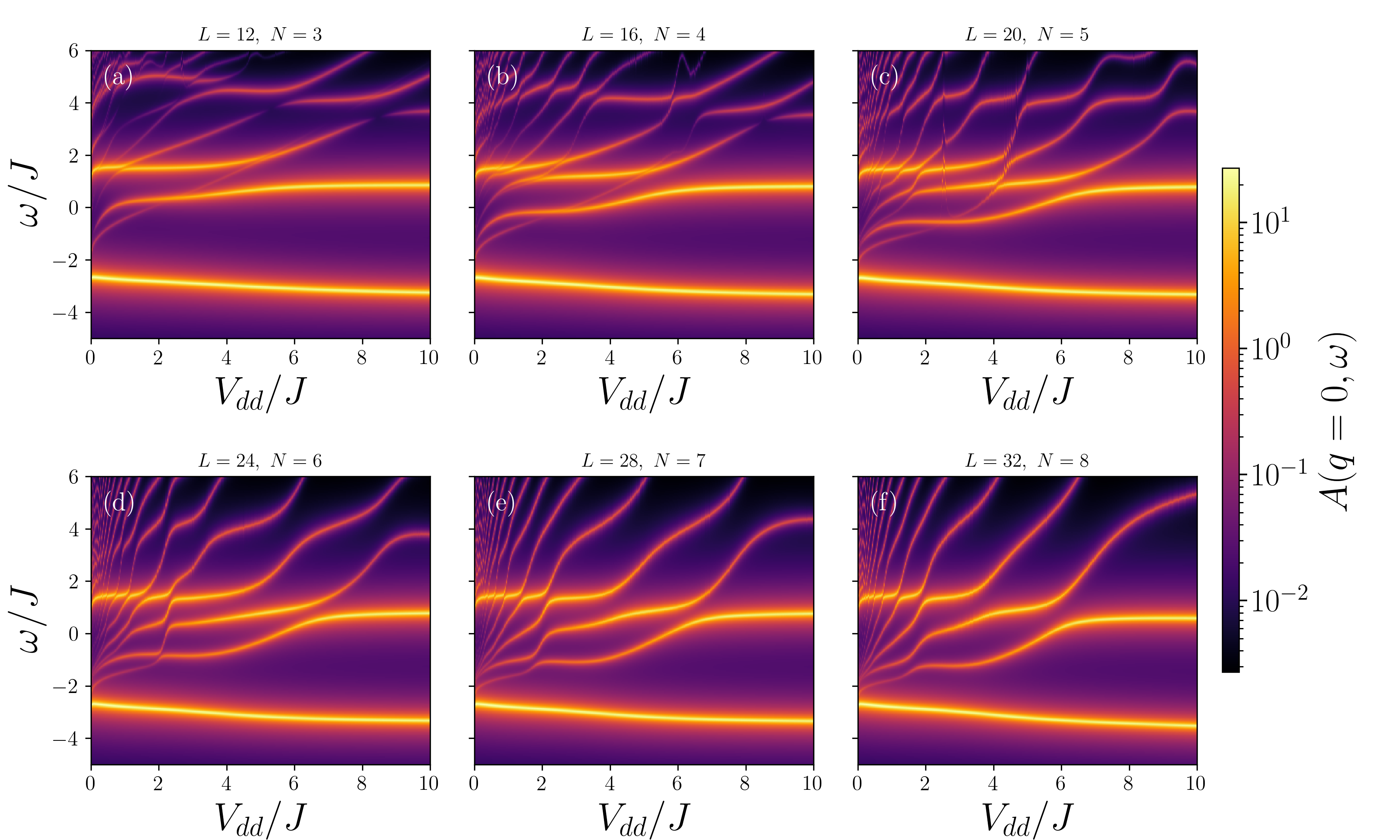}
    \caption{Finite-size comparison of the zero-momentum polaron spectral function versus $V_{dd}$ for $(L,N)=(12,3)$, $(16,4)$, $(20,5)$, $(24,6)$, $(28, 7),$ and $(32, 8)$. All panels use $n=1/4$, $g=-5J$, hard-core local occupation, 75 Lanczos steps, and Lorentzian broadening $\Gamma=0.05J$. Each panel is displayed on logarithmic color scale.}
    \label{fig:wigner_finite_size}
\end{figure*}

Fig.~\ref{fig:wigner_finite_size} compares the zero-momentum dipolar-interaction scan at fixed density $n=1/4$ for six system sizes, $L=12$, $16$, $20$, $24$, $28$, and $32$. 
The attractive branch 
position and oscillator strength are robust through different sizes. Increasing the size adds spectral lines to the molecule-hole continuum and to the scattering continuum, and redistributes the weights. However, a Wigner polaron branch can be identified across the different sizes. For small system sizes, some spurious lines intersect the Wigner polaron branch and give rise to avoided crossings; however, the position of the Wigner polaron branch remains stable, and for large system size it features an avoided crossing only with respect to the repulsive polaron branch.

\section{Polaron in an external periodic potential}
\label{app:sine}

We use an external sinusoidal potential as a toy model to identify the spectral signatures of a periodic bath,
\begin{equation}
    \hat{H}_{\mathrm{ext}}=V_{ext}\sum_x\cos(q_{ext}x)\hat{n}_x.
\end{equation}
The potential acts only on the bath. We choose $q_{\mathrm{ext}}=\pi/2$ to match the four-site crystalline order induced by dipolar interactions at quarter filling in the thermodynamic limit.

\begin{figure*}
    \centering
\includegraphics[width = \linewidth]{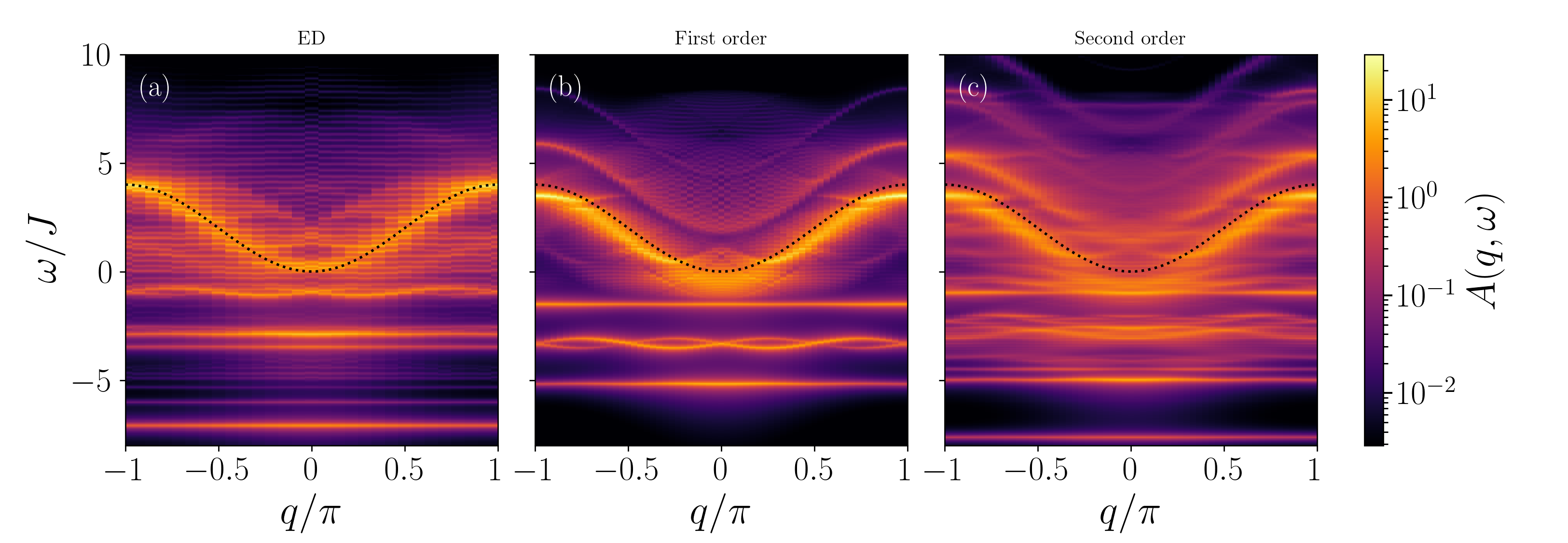}
    \includegraphics[width=\textwidth]{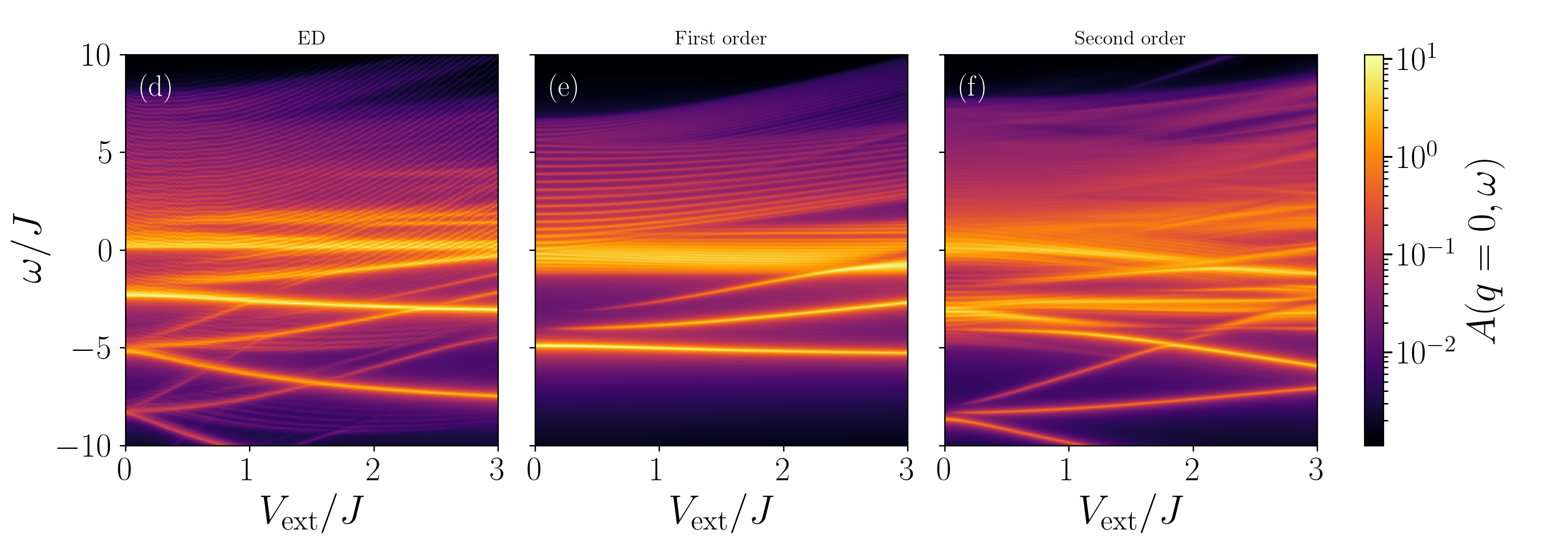}
    \caption{Polaron spectral function for noninteracting bosons in an external sinusoidal potential, from (a,d) ED, (b,e) first-order Bogoliubov-Chevy theory, and (c,f) second-order Bogoliubov-Chevy theory. Top row: momentum-resolved spectra at $V_{ext}=2J$, with $L=28$, $N=7$ for ED and $L=60$, $N=15$ for Chevy theory. Bottom row: zero-momentum spectra versus $V_{ext}$, with the same parameters for all three calculations.
    All panels use $n=1/4$, $g=-5J$, $U=0$ and $q_{\mathrm{ext}}=\pi/2$.}
    \label{fig:Sine_chevy}
    \label{fig:free_boson_Vext_comparison}
\end{figure*}

For noninteracting bosons ($U=0$), we compare ED with first- and second-order Bogoliubov-Chevy theory. Figure~\ref{fig:Sine_chevy} shows the momentum-resolved spectra (top row) and their evolution with $V_{ext}$ at zero momentum (bottom row). All three calculations show band folding, while second-order Chevy theory gives closer agreement with ED than first order. The scan in $V_{ext}$ provides a simple comparison with the Wigner-polaron spectrum and tests which ED features are captured by the two variational truncations. The ED spectrum also contains extra bound-state branches and a different distribution of spectral weight. These features are missing from the Bogoliubov-Chevy result because that approximation includes only a limited number of bath excitations around the impurity.

The strength of these effects can be controlled with $V_{ext}$. As it increases, the shifted branches mix more strongly: their crossings become avoided crossings, and spectral weight moves from one folded band to another. Some features also repeat after a momentum $\pi=2q_{\mathrm{ext}}$. This is the second harmonic of the response.

Fig.~\ref{fig:free_boson_Vext_comparison} isolates the effect of the imposed periodic potential in the absence of bath interactions.  It provides a reference for separating ordinary band folding and avoided crossings from additional branches generated by correlations in the dipolar gas.

The external potential therefore gives us a simple reference for the dipolar case. Band folding and avoided crossings already appear because the bath is periodic. The additional branches of the dipolar gas, and the way their energies and weights change, instead contain information about the collective excitations of the crystal and about how strongly the crystal is held together by interactions.

\end{document}